\documentclass[journal]{IEEEtran}

\usepackage{amsmath,amssymb}
\usepackage{bm}
\usepackage{booktabs}
\usepackage{array}
\usepackage{cite}
\usepackage{graphicx}
\usepackage[caption=false,font=footnotesize]{subfig}
\usepackage{url}
\usepackage{placeins}

\newtheorem{lemma}{Lemma}
\newtheorem{proposition}{Proposition}
\newtheorem{theorem}{Theorem}
\newtheorem{corollary}{Corollary}

\newcommand{\cM}{\mathcal{M}}
\newcommand{\cN}{\mathcal{N}}
\newcommand{\cO}{\mathcal{O}}
\newcommand{\cS}{\mathcal{S}}
\newcommand{\cV}{\mathcal{V}}
\newcommand{\cL}{\mathcal{L}}
\newcommand{\E}{\mathbb{E}}
\newcommand{\R}{\mathbb{R}}
\newcommand{\C}{\mathbb{C}}
\newcommand{\sg}{\operatorname{sg}}

\newcommand{\tablecell}[2]{\begin{tabular}[t]{@{}l@{}}#1\\#2\end{tabular}}

\begin{document}

\bstctlcite{IEEEtran:BSTcontrol}

\title{Wireless World Model Toward AI-Native Air Interfaces: A Multimodal Foundation Model for Generalizable Physical-Layer Intelligence}

\author{Yuhang~Zhou,
        Xiaoran~Liu,
        Xiaoying~Zhang,
        Jun~Xiong,
        and~Haitao~Zhao,~\IEEEmembership{Senior Member,~IEEE}%
\thanks{This work is supported by the General Program of the National Natural Science Foundation of China under Grants 62101569 and 62371462, and the Key Program of the Joint Funds under Grant U2441226.}%
\thanks{Yuhang Zhou, Xiaoying Zhang, Xiaoran Liu, Jun Xiong, and Haitao Zhao are with the College of Electronic Science and Technology, National University of Defense Technology, Changsha 410073, China (e-mail: \{zhouyuhang, liuxiaoran10, zhangxiaoying, xj8765, haitaozhao\}@nudt.edu.cn). \textit{(Corresponding authors: Xiaoran Liu and Haitao Zhao.)} }%
}

\markboth{IEEE JOURNAL ON SELECTED AREAS IN COMMUNICATIONS}%
{Zhou \MakeLowercase{\textit{et al.}}: Wireless World Model Toward an AI-Native Air Interface}

\maketitle

\begin{abstract}
Existing data-driven physical-layer methods often show limited generalization across different scenarios.
Most primarily learn the statistical dependencies present in channel state information (CSI) and cannot explicitly model how user mobility through the propagation geometry drives channel dynamics. 
This paper presents the Wireless World Model (WWM), a multimodal foundation model that jointly encodes CSI, user trajectories, and point clouds.
The WWM combines a multimodal mixture-of-experts (MMoE) encoder with a Joint-Embedding Predictive Architecture (JEPA) to predict latent representations of masked multimodal tokens.
This objective is designed to suppress nuisance variations not explained by geometry and motion while emphasizing factors shared across the three modalities, steering WWM toward geometry- and mobility-dependent channel dynamics.
To mitigate representation collapse, we develop electromagnetic sketched isotropic Gaussian regularization (EM-SIGReg).
EM-SIGReg whitens latent temporal states with a propagation-dependent electromagnetic kernel, thereby aligning latent temporal statistics with the corresponding propagation conditions.
We further use dense predictive loss and deep self-supervision to preserve fine-grained spatial and temporal structure.
Pretrained on a large ray-traced multimodal dataset, WWM supports
channel prediction, CSI feedback, beam prediction, localization,
and wireless environment reconstruction. 
Across these tasks, WWM achieves state-of-the-art performance and generalizes well to unseen channel environments, velocities, and frequencies.
These results suggest that WWM can serve as a common backbone for AI-native air interfaces, in which AI is fundamentally integrated into core physical-layer functions.
\end{abstract}


\IEEEpeerreviewmaketitle

\section{Introduction}

\IEEEPARstart{R}{ecent} studies have articulated the vision of an AI-native 6G air interface, in which AI is integrated into core physical-layer functions rather than added as an auxiliary tool~\cite{farhadi2025hexaview,zheng2026ainative}. 
An AI-native air interface therefore motivates more than a collection of task-specific neural networks. 
Physical-layer tasks such as channel prediction and CSI feedback depend on the same evolving propagation environment~\cite{liu2025wifo}.
Beam prediction and localization rely on the same environment as well, yet are commonly addressed by separate models~\cite{alrabeiah2020beam,salihu2022localization}.
Although their outputs differ, these tasks depend on a common latent cause: the geometry- and mobility-dependent propagation state~\cite{moon2026multimodal,saad2025aginative}.
This separation can require retraining or adaptation when the deployment environment, user velocity, or carrier frequency changes~\cite{liu2025wifo}.
It also limits the reuse of geometry, mobility, and channel-evolution knowledge across tasks.
These limitations motivate a shared predictive state that connects multimodal perception to multiple physical-layer functions~\cite{saad2025aginative}.
Our objective is to learn a reusable state that provides an environment-grounded representation of the evolving propagation process.

Existing physical-layer methods reveal both the value and the limits of task-specific modeling. 
Model-driven channel predictors exploit delay, angle, and Doppler structure~\cite{yin2020pad}, while Transformer-based predictors learn temporal mappings from CSI~\cite{jiang2022transformer}. 
Feedback networks such as QCRNet learn task-specific compression and reconstruction~\cite{zhang2024qcrnet}.
Cross-band beam prediction and CSI localization likewise use separate output-specific networks~\cite{alrabeiah2020beam,salihu2022localization}. These methods can be effective under their respective protocols.
However, small task-specific networks have limited capacity to learn complex electromagnetic propagation dynamics~\cite{liu2025wifo}.
Training on a single task under a fixed data distribution limits generalization to unseen propagation environments and mobility conditions~\cite{liu2025wifo}.
Consequently, these backbones learn specialized input--output mappings rather than a reusable propagation state for multiple air-interface functions.

Wireless foundation models mitigate task fragmentation through large-scale task-agnostic pretraining. 
WiFo uses space--time--frequency masking to learn reusable representations for channel prediction~\cite{liu2025wifo}. 
WiFo-CF extends large-scale self-supervised pretraining to CSI feedback~\cite{WiFo_CF}. 
LLM4CP adapts a pretrained large language model (LLM) to channel prediction while freezing most of its parameters~\cite{liu2024llm4cp}.
A multi-task physical-layer LLM uses a single backbone for precoding, signal detection, and channel prediction~\cite{zheng2026llmphy}.
However, these models still learn mainly from signal-domain observations and do not explicitly represent the environmental factors that generate CSI.
This limitation marks the gap between signal-centric foundation models and wireless world models.
A foundation model is characterized primarily by how it is pretrained and reused across tasks.
A world model additionally provides an environment-grounded representation and predicts how this representation evolves~\cite{saad2025aginative}.
For wireless systems, the model should learn geometry- and mobility-dependent channel dynamics from this representation~\cite{saad2025aginative}.

Constructing such an environment-grounded representation requires observations beyond CSI.
CSI provides only a partial view of the propagation state, and similar CSI histories may arise from different motion, blockage, and scattering conditions~\cite{moon2026multimodal}.
Additional model capacity alone cannot resolve this missing-state ambiguity.
UE trajectories provide displacement and velocity information, from which Doppler-related quantities can be inferred.
Semantic 3-D point clouds provide geometric information about reflectors and blockers~\cite{cheng2024synesthesia}.
The Wireless World Model combines these modalities to relate environmental dynamics to CSI evolution and learn geometry- and mobility-dependent channel dynamics~\cite{cheng2024synesthesia}.
Predictive representation learning provides a natural mechanism for constructing this environment-grounded state from multimodal observations~\cite{saad2025aginative}.
Joint-Embedding Predictive Architecture (JEPA) has emerged as a representative design for this world-modeling paradigm~\cite{bardes2024vjepa}.
JEPA predicts the representation of a masked or future target from visible context instead of reconstructing all input details~\cite{bardes2024vjepa,assran2025vjepa2}.
This predictive formulation supports hidden-state inference in video understanding~\cite{bardes2024vjepa} and future-state prediction~\cite{assran2025vjepa2}.
Dense-feature learning further shows that predictive objectives can preserve localized structure~\cite{murlabadia2026vjepa21}.
These properties suit wireless tasks that require both channel-evolution prediction and localized physical features.

The predictive objective of a world model introduces a central optimization problem: representation collapse, in which different inputs are mapped to indistinguishable representations~\cite{balestriero2025lejepa}. 
Existing remedies can be divided into heuristic stabilization and distributional regularization. 
Heuristic methods use stop-gradient paths, asymmetric views, teacher--student targets with exponential-moving-average updates, and explicit normalization or whitening layers~\cite{chen2021exploring,caron2021emerging,ermolov2021whitening}.
Although these methods can mitigate representation collapse, their effectiveness depends on architectural choices and carefully tuned training schedules, making JEPA optimization brittle~\cite{balestriero2025lejepa}.
Distributional regularization provides a more principled alternative. Sketched Isotropic Gaussian Regularization (SIGReg) matches the distributions of random 1-D projections of embeddings to those of a standard isotropic Gaussian~\cite{balestriero2025lejepa}.
However, SIGReg imposes a condition-independent marginal prior and does not constrain temporal covariance.
Classical Clarke--Jakes models show that temporal channel correlation varies with Doppler frequency and user motion~\cite{jakes1974microwave}. 
Electromagnetic-kernel learning further relates channel correlation to propagation geometry and system conditions~\cite{li2026stem}. 
Applying SIGReg alone can therefore ignore temporal structure that is informative for propagation prediction.
These observations motivate a regularizer that retains SIGReg’s anti-collapse property while aligning latent temporal statistics with propagation conditions.

Existing wireless foundation models mainly use masked reconstruction or prediction to learn channel correlations from large-scale CSI data~\cite{liu2025wifo,WiFo_CF,guler2026contrawimae}. 
Because the loss is often concentrated on masked tokens at the final layer, visible tokens and intermediate features receive limited direct predictive supervision. 
Layerwise analyses show that deeper encoder layers increasingly aggregate global semantics, whereas earlier layers retain more localized structure~\cite{bolya2025perceptionencoder}.
This hierarchy matters for wireless tasks.
Channel prediction requires a globally coherent spatiotemporal propagation state, whereas CSI feedback, beam prediction, localization, and wireless environment reconstruction require localized features~\cite{moon2026multimodal,li2026stem}. 
A final-layer masked-token loss alone may not preserve both types of information.
We therefore use dense predictive loss across tokens and deep self-supervision across encoder depths to support global prediction and local feature fidelity. 

\subsection{Contributions}

Task-specific models do not by themselves provide a reusable foundation for the air interface. 
Wireless foundation models improve reuse through large-scale pretraining, yet signal-centric representations do not explicitly encode the geometry and mobility that govern channel evolution. 
Accordingly, our framework should learn an environment-grounded representation while mitigating representation collapse and preserving fine-grained token structure.
The main contributions are as follows.

\begin{itemize}
\item We propose the Wireless World Model (WWM), which learns geometry- and mobility-dependent channel dynamics. 
Its multimodal mixture-of-experts (MMoE) backbone combines shared attention with modality-specific experts to model cross-modal interactions without erasing modality-specific statistics. 
Training shifts the objective from signal reconstruction to predicting masked multimodal states in a shared representation space.

\item We develop EM-SIGReg, a physics-conditioned framework to mitigate representation collapse. 
It applies SIGReg after whitening latent states with an electromagnetic kernel. 
EM-Tangent matches latent temporal changes to propagation-induced physical scales. Temporal-Rank regularization constrains the covariance and effective rank of temporal differences. EM-Modal matches latent and CSI lag profiles, while kernel whitening regularizes the propagation-conditioned distribution.

\item Existing final-layer masked-token objectives provide limited supervision for the global--local feature hierarchy.
We introduce an electromagnetic-kernel-weighted dense predictive loss for visible and masked tokens and deep self-supervision across encoder depths.
Together, these objectives preserve global propagation dynamics and localized geometric and space--time--frequency features for diverse air-interface tasks.

\item We construct a large-scale ray-traced multimodal channel dataset covering 8 dense urban districts. Each sample contains MIMO CSI, a UE trajectory, and a 3-D point cloud, with unseen environments, velocities, and frequencies. 
Evaluations on five downstream tasks show state-of-the-art WWM performance.
\end{itemize}

The paper is organized as follows. Section~\ref{sec:system_model} formulates the WWM system model. Section~\ref{sec:physics_learning} develops physics-conditioned predictive learning and task interfaces. Section~\ref{sec:dataset} describes the ray-traced dataset, and Section~\ref{sec:results} reports the experimental results. Section~\ref{sec:conclusion} concludes the paper.

\section{System Model and Problem Formulation}
\label{sec:system_model}
This section defines the multimodal propagation state and formulates WWM learning from partial observations. 

\subsection{System Description and Channel Model}

We use a geometric multipath model in which motion, array geometry, and local scattering determine the mobile-MIMO covariance~\cite{abdi2002space,yoo2016geometry}. 
Consider an OFDM system with $N_{\mathrm{t}}$ transmit ports, $N_{\mathrm{r}}$ receive ports, and $K$ subcarriers. At time $t$ and subcarrier $k$, the channel is modeled as
\begin{equation}
\begin{split}
\bm{H}_{t}[k]
=\sum_{q=1}^{Q_t} &\alpha_{q,t}
e^{-j2\pi f_k\tau_{q,t}}
\bm{a}_{\mathrm{r}}(\vartheta_{q,t})
\bm{a}_{\mathrm{t}}^{H}(\varphi_{q,t})
+\bm{N}_{t}[k],
\end{split}
\label{eq:channel_model}
\end{equation}
where $Q_t$ is the number of paths, $\alpha_{q,t}$ and $\tau_{q,t}$ are their gains and delays, and $\vartheta_{q,t}$ and $\varphi_{q,t}$ are the receive and transmit angles. With $f_k=f_{\mathrm c}+(k-1)\Delta f$, $\bm N_t[k]$ absorbs noise and unresolved paths, while time-varying gains and angles capture UE-induced Doppler. These quantities define the unobserved state $\bm{s}_t\in\cS$, which contains user pose and velocity, relevant scatterers, and path parameters.

\begin{figure}[!t]
    \centering
    \includegraphics[width=\columnwidth]{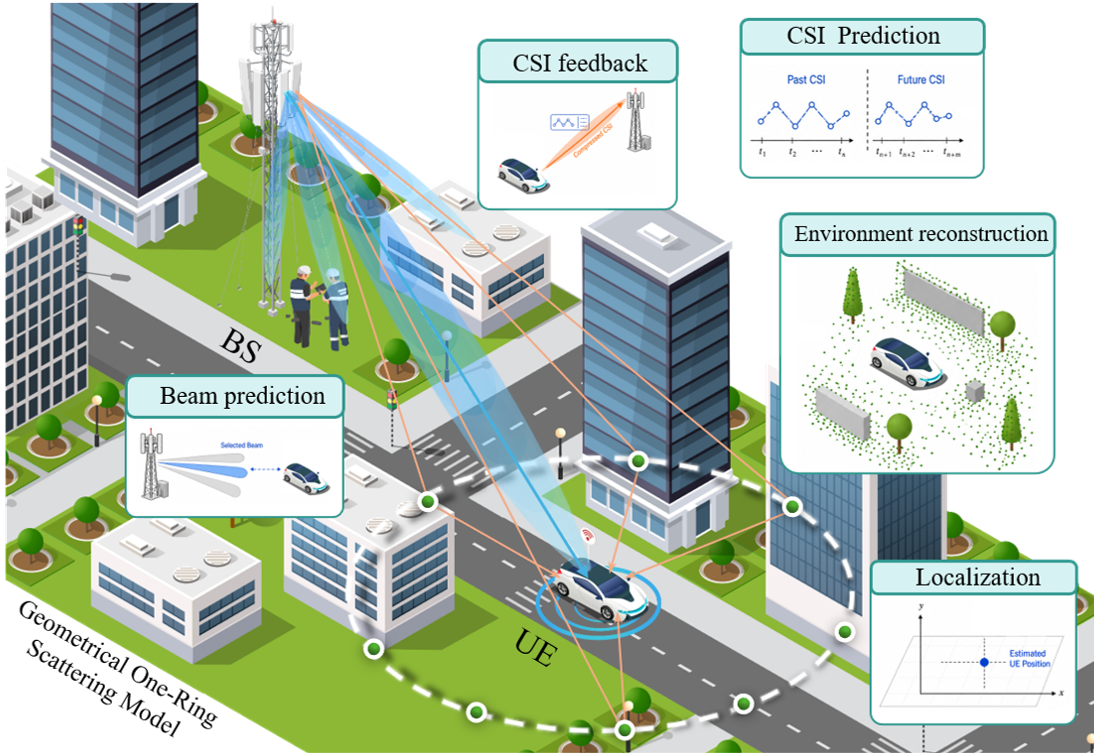}
    \caption{WWM operating scenario and physical-layer interfaces.}
    \label{fig:wwm-overview}
\end{figure}

Following~\cite{zhu2025eit,li2026stem}, a locally homogeneous source-free field satisfies
\begin{equation}
(\nabla_{\bm x}^{2}+k_0^2)\bm E_{\bm c}(\bm x,t)=\bm 0,
\qquad
\nabla_{\bm x}\!\cdot\!\bm E_{\bm c}(\bm x,t)=0.
\label{eq:em_field_constraints}
\end{equation}
For uncorrelated angular components with power density $\nu_{\bm c}\geq0$ and local velocity $\bm v_{\bm c}$, these constraints yield the transverse plane-wave covariance
\begin{equation}
\begin{split}
\bm K_{\mathrm{EM}}&(\bm x,t;\bm x',t'\mid\bm c)
=\E[\bm E_{\bm c}(\bm x,t)\bm E_{\bm c}^{H}(\bm x',t')]\\
&=\int_{\mathbb S^2}\bm P_{\perp}(\bm\omega)\nu_{\bm c}(\bm\omega)
e^{\mathrm j k_0\bm\omega^T[\bm x-\bm x'
+\bm v_{\bm c}(t-t')]}\,\mathrm d\bm\omega,
\end{split}
\label{eq:em_angular_kernel}
\end{equation}
where $k_0=2\pi f_{\mathrm c}/c_0$ and $\bm P_{\perp}(\bm\omega)=\bm I-\bm\omega\bm\omega^T$ projects the field onto the transverse subspace. A multimodal sample is
\begin{equation}
\cO_n=\left(\bm{H}_n,\bm{R}_n,\bm{\mathcal P}_n,\bm{c}_n\right),
\label{eq:multimodal_observation}
\end{equation}
where $\bm H_n$, $\bm R_n$, and $\bm{\mathcal P}_n$ are the CSI sequence, UE trajectory, and UE-centered local semantic point cloud, respectively, and $\bm c_n$ contains system conditions. The point cloud records nearby reflectors and blockers, consistent with the receiver-side 1-ring model~\cite{yoo2016geometry}, whereas CSI retains the realized multipath response. Fig.~\ref{fig:wwm-overview} places these observations at the input of the five downstream interfaces. Different geometry or velocity can produce similar CSI histories but different futures. The additional constraints from motion and geometry can reduce this uncertainty,
\begin{equation}
\begin{aligned}
\mathsf{H}\!\left(\bm{s}_t\mid\bm{H}_{\leq t},\bm{R}_{\leq t},\bm{\mathcal P}\right)
&=\mathsf{H}\!\left(\bm{s}_t\mid\bm{H}_{\leq t}\right)
-I\!\left(\bm{s}_t;\bm{R}_{\leq t},\bm{\mathcal P}\mid\bm{H}_{\leq t}\right)\\
&\leq\mathsf{H}\!\left(\bm{s}_t\mid\bm{H}_{\leq t}\right),
\end{aligned}
\label{eq:conditional_entropy}
\end{equation}
where $\mathsf{H}(\cdot\mid\cdot)$ denotes conditional entropy and
$I(\cdot;\cdot\mid\cdot)\geq0$ is conditional mutual information.

\subsection{Unified Partial-Observation Formulation}
\label{sec:problem_formulation}

The reduced conditional uncertainty in~\eqref{eq:conditional_entropy} motivates the partial-observation formulation.
Task-specific models learn a direct mapping from CSI to a predefined output, whereas language-model-based methods adapt token-sequence modeling to wireless observations~\cite{liu2024llm4cp,zheng2026llmphy}. The WWM instead learns a shared predictive representation of the propagation process. The same encoder maps visible multimodal tokens to a context state and the complete view to latent targets. A predictor estimates the representations of masked or future targets following the JEPA principle~\cite{bardes2024vjepa}. The target representations are detached from the predictive gradient. No exponential-moving-average teacher or separate target encoder is used. EM-SIGReg provides the anti-collapse constraint and aligns latent temporal statistics with propagation conditions, extending SIGReg~\cite{balestriero2025lejepa}. Thus, WWM pretraining emphasizes predictable cross-modal propagation structure rather than a direct task output or reconstruction of every input detail.

Each physical-layer task observes only part of the propagation state. We therefore represent its input as a visible subset of the complete CSI tensor and supplement it with motion and local geometry. Let
\begin{equation}
\bm{H}_n=\left\{\bm{H}_{n,t}[k]\right\}_{t=1,k=1}^{T,K}
\in\mathbb{C}^{T\times K\times N_{\mathrm{r}}\times N_{\mathrm{t}}},
\label{eq:csi_sequence}
\end{equation}
where $T$ and $K$ are the numbers of time instants and subcarriers or subbands. The processed CSI input is $\bm{Y}_n=\mathcal{T}_{\mathrm{CSI}}(\bm{H}_n)\in\mathbb{R}^{C_{\mathrm{ri}}\times T\times N_{\mathrm{t}}\times (N_{\mathrm{r}}K)}$, where $C_{\mathrm{ri}}$ is the real--imaginary channel dimension and $\mathcal{T}_{\mathrm{CSI}}(\cdot)$ is the preprocessing transform defined in Section~\ref{sec:dataset}.

\begin{figure}[!t]
\centering
\subfloat[Random masking\label{fig:masking-random}]{%
  \includegraphics[width=0.27\columnwidth]{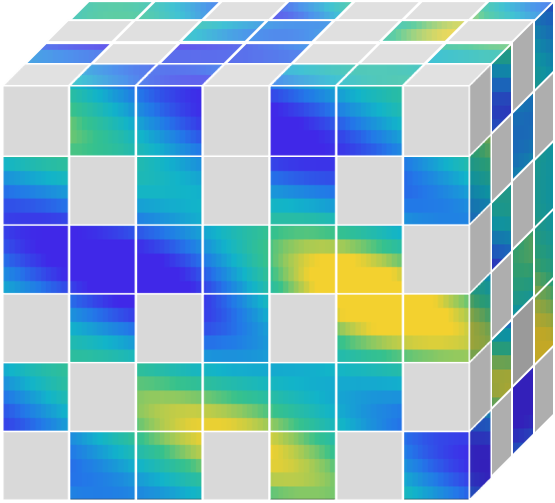}}\hspace{0.04\columnwidth}%
\subfloat[Time masking\label{fig:masking-time}]{%
  \includegraphics[width=0.27\columnwidth]{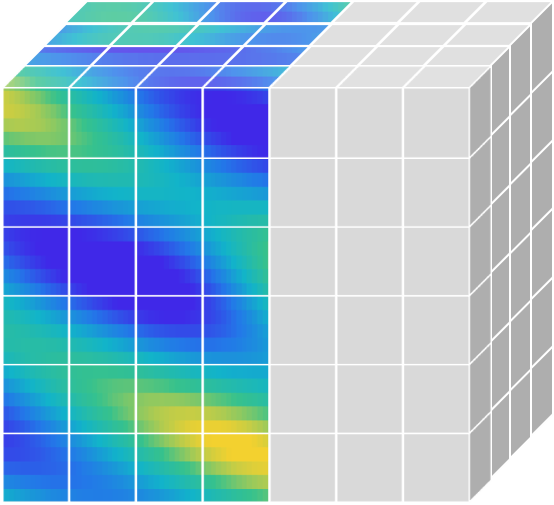}}\hspace{0.04\columnwidth}%
\subfloat[Frequency mask\label{fig:masking-frequency}]{%
  \includegraphics[width=0.27\columnwidth]{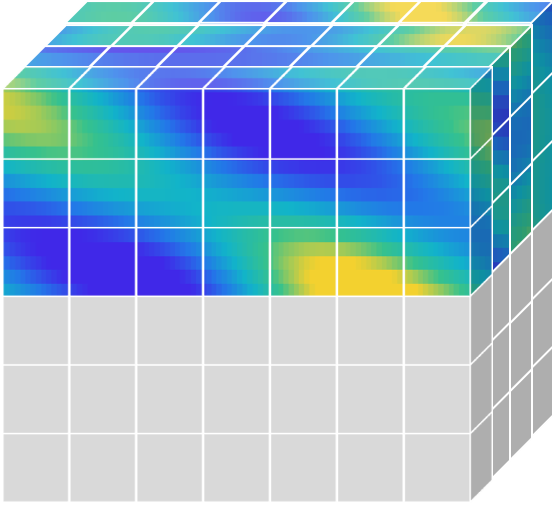}}
\caption{Masking strategies for CSI.}
\label{fig:masking-strategies}
\end{figure}

Let $\mathcal{I}_{\mathrm{H}}$, $\mathcal{I}_{\mathrm{R}}$, and $\mathcal{I}_{\mathrm{P}}$ denote the complete CSI, trajectory, and point-cloud token index sets, respectively. Their visible subsets are $\Omega_{\mathrm{H}}\subseteq\mathcal{I}_{\mathrm{H}}$, $\Omega_{\mathrm{R}}\subseteq\mathcal{I}_{\mathrm{R}}$, and $\Omega_{\mathrm{P}}\subseteq\mathcal{I}_{\mathrm{P}}$; the complements are $\bar{\Omega}_{m}=\mathcal{I}_{m}\setminus\Omega_{m}$ for $m\in\{\mathrm{H},\mathrm{R},\mathrm{P}\}$. For any modality $X$, $X_{\Omega}$ denotes restriction to the indices in $\Omega$. A mask realization $\mathfrak{m}=(\Omega_{\mathrm{H}},\Omega_{\mathrm{R}},\Omega_{\mathrm{P}})$ therefore defines the visible multimodal view
\begin{equation}
\mathcal{V}_{n,\mathfrak{m}}
=\left(
  \bm{Y}_{n,\Omega_{\mathrm{H}}},
  \bm{R}_{n,\Omega_{\mathrm{R}}},
  \bm{\mathcal P}_{n,\Omega_{\mathrm{P}}},
 \bm{c}_n
 \right),
\label{eq:multimodal_visible_view}
\end{equation}
where $\bm R_n$ and $\bm{\mathcal P}_n$ are the trajectory and point-cloud observations defined in~\eqref{eq:multimodal_observation}. WWM uses random, temporal, and frequency masks for CSI completion; during pretraining, trajectory masks hide motion tokens for localization-related learning, and point-cloud masks hide geometry tokens for environment reconstruction (Fig.~\ref{fig:masking-strategies}). The latent-space objective introduced below predicts masked or future representations rather than raw observations.

\begin{figure*}[!t]
\centering
\includegraphics[width=\textwidth]{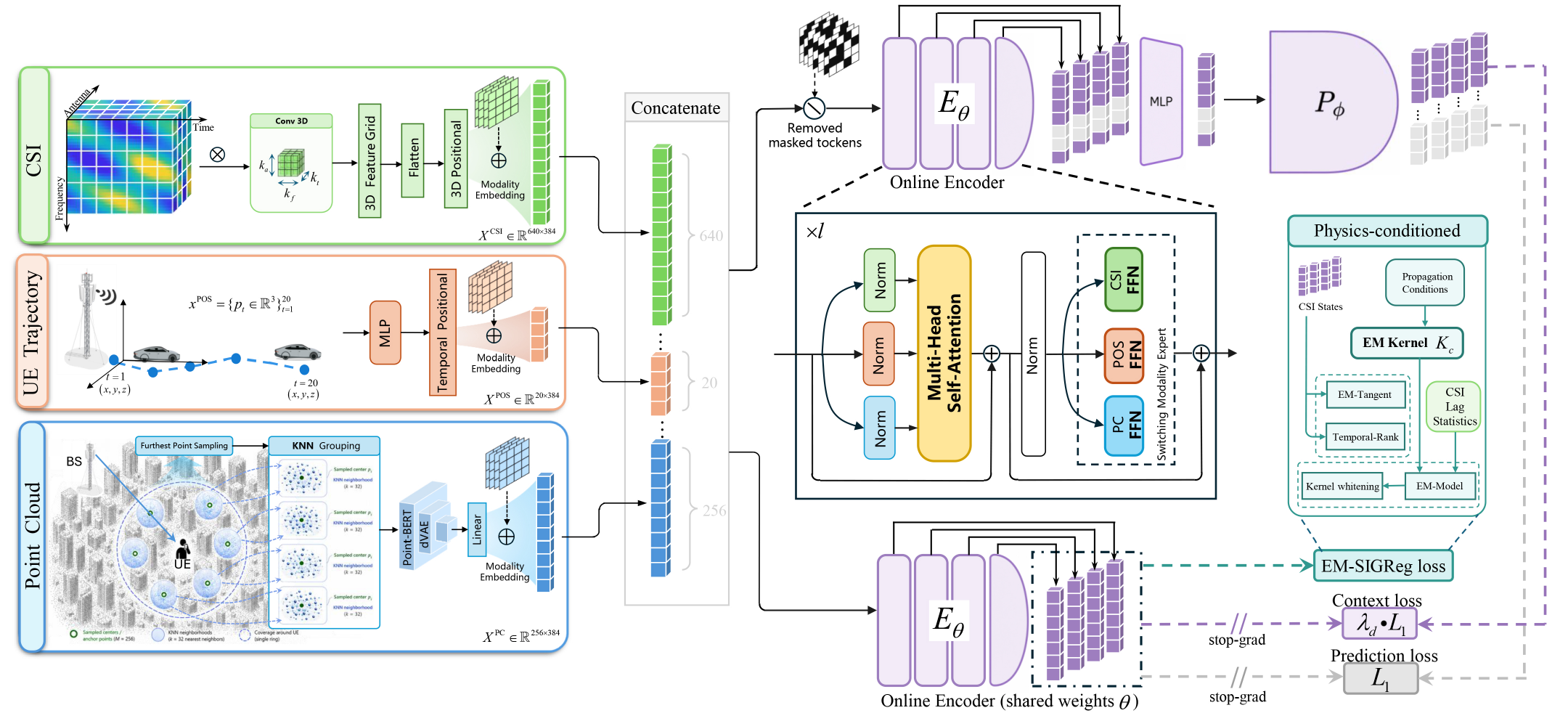}
\caption{Architecture and 3-term pretraining objective of the WWM.}
\label{fig:network}
\end{figure*}

\subsection{World-Model Objective}

These masks define the protocols used below. We now formalize the corresponding latent-space training objective. Let $\Theta=\{\theta,\phi,\psi\}$ collect the shared encoder, predictor, and regularization projectors. 
The mask distribution is a mixture of protocol distributions,
\begin{equation}
\pi(\mathfrak{m})
=\sum_{q\in\mathcal{Q}}\rho_q\,\pi_q(\mathfrak{m}),
\qquad
\rho_q\geq0,\quad \sum_{q\in\mathcal{Q}}\rho_q=1,
\label{eq:mask_distribution}
\end{equation}
where $\mathcal{Q}$ indexes the masking protocols defined above. The coefficients $\lambda_{\mathrm{ctx}}$ and $\lambda_{\mathrm{EM}}$ are nonnegative loss weights. We draw $\mathfrak{m}\sim\pi(\mathfrak{m})$ and solve
\begin{subequations}
\begin{equation}
\underset{\Theta}{\operatorname{minimize}}\quad
\mathbb{E}_{n,\mathfrak{m}}\big[
 \mathcal{L}_{\mathrm{pred}}
 +\lambda_{\mathrm{ctx}}\mathcal{L}_{\mathrm{ctx}}
 +\lambda_{\mathrm{EM}}g(s)\mathcal{L}_{\mathrm{EM\text{-}SIGReg}}
\big]
\label{prob:world_model_pretraining}
\end{equation}
\noindent
\begin{minipage}[c]{0.46\columnwidth}
\begin{equation*}
\bm{Z}^{+}_n=\sg\!\left(E_{\theta}(\mathcal{O}_n)\right),
\end{equation*}
\end{minipage}\hfill
\begin{minipage}[c]{0.53\columnwidth}
\begin{equation}
\widehat{\bm{Z}}_n=P_{\phi}\!\left(E_{\theta}(
\mathcal{V}_{n,\mathfrak{m}}),\mathfrak{m}\right)
\label{con:world_model_prediction}
\end{equation}
\end{minipage}
\begin{equation}
\Omega_{\mathrm{H}}\cap\bar{\Omega}_{\mathrm{H}}=\varnothing,\quad
\Omega_{\mathrm{R}}\cap\bar{\Omega}_{\mathrm{R}}=\varnothing,\quad
\Omega_{\mathrm{P}}\cap\bar{\Omega}_{\mathrm{P}}=\varnothing
\label{con:world_model_masks}
\end{equation}
\end{subequations}

EM-SIGReg uses the UE displacement $\Delta\bm r_{n,t}$, speed $v_{n,t}$, carrier frequency $f_{\mathrm c,n}$, latent sampling interval $p_T\Delta t$, derived Doppler spread $f_{D,n,t}^{\mathrm{spr}}$, and measured CSI lag correlation $\rho_n^{\mathrm{CSI}}(\ell)$. The normalization scales $s_r$, $s_v$, and $s_f$ are estimated from the training set. In~\eqref{prob:world_model_pretraining}, $s$ is the optimization step, and $g(s)=\min\{(s+1)/S_{\mathrm{EM}},1\}$ is a dimensionless linear warm-up schedule over $S_{\mathrm{EM}}$ steps that gradually activates EM-SIGReg after predictive training begins. It is not a physical quantity. The encoder maps multimodal observations to the WWM predictive state and $P_{\phi}$ estimates missing or future latent variables,
\begin{equation}
\bm{Z}_{t}=E_{\theta}(\cO_{\leq t}),\qquad
\widehat{\bm{Z}}_{t+1:t+T_{\mathrm{p}}}
=P_{\phi}(\bm{Z}_{\leq t},\cM),
\label{eq:world_model}
\end{equation}
where $\cM$ specifies unobserved tokens. Equation~\eqref{eq:world_model} is the shared interface: pretraining teaches $P_{\phi}$ to complete hidden or future tokens, and lightweight heads read out the resulting predictive state.\footnote{The current release, provided for peer review, contains a subset of the training and test datasets and the complete training code. These resources are available at \protect\url{https://github.com/Yuhangnudt/Wireless-World-Model} and \protect\url{https://zenodo.org/records/22171975}. The complete dataset, pretrained weights, and full reproduction resources will be released upon acceptance of this paper.}

\subsection{Multimodal Mixture-of-Experts Architecture}

To implement the predictive interface in~\eqref{eq:world_model}, the WWM uses the multimodal mixture-of-experts architecture shown in Fig.~\ref{fig:network}. The figure traces CSI, trajectory, and point-cloud tokens through the encoder and predictor and identifies where the 3 terms in~\eqref{prob:world_model_pretraining} supervise the training pipeline. The 3 tokenizers map their respective observations to a common width $D$. A 3-D convolution with kernel and stride $\bm p=(p_T,p_{\mathrm t},p_{\mathrm{rk}})$ produces $N_{\mathrm{csi}}=(T/p_T)(N_{\mathrm t}/p_{\mathrm t})(N_{\mathrm r}K/p_{\mathrm{rk}})$ tokens, assuming divisible dimensions. A 3-D sinusoidal code encodes time and the 2 matrix axes. The raw point cloud $\bm{\mathcal P}_n$ is grouped into $N_{\mathrm{pc}}$ regions and tokenized by the discrete variational autoencoder (dVAE) introduced in Point-BERT~\cite{yu2022pointbert}; a multilayer perceptron maps the trajectory to $N_{\mathrm{tr}}$ tokens. Hence, the full sequence contains $N=N_{\mathrm{csi}}+N_{\mathrm{pc}}+N_{\mathrm{tr}}$ tokens. Let $\bm{X}_n^{(m)}\in\mathbb{R}^{N_m\times D}$ denote the embedded tokens of modality $m\in\{\mathrm{csi},\mathrm{pc},\mathrm{tr}\}$. Specifically, $\bm{X}_n^{(\mathrm{csi})}=\tau_{\mathrm{csi}}(\bm Y_n)$, $\bm{X}_n^{(\mathrm{pc})}=\tau_{\mathrm{pc}}(\bm{\mathcal P}_n)$, and $\bm{X}_n^{(\mathrm{tr})}=\tau_{\mathrm{tr}}(\bm R_n)$; $\bm{X}_n^{(\mathrm{pc})}$ is the point-cloud token sequence $X^{\mathrm{PC}}$ in Fig.~\ref{fig:network}. 
Here $p_T$ is the temporal patch size, $p_{\mathrm t}$ is the transmit-port patch size, and $p_{\mathrm{rk}}$ is the receive-port/subband patch size. For notational simplicity, we omit the sample index. Each encoder block then applies modality-specific normalization followed by shared multi-head self-attention,
\begin{equation}
\bm{U}=\bm{X}+\operatorname{MHSA}\!\left(
\operatorname{cat}_{m}\left[\operatorname{LN}_{m}^{\mathrm{a}}(\bm{X}^{(m)})\right]
\right).
\label{eq:shared_attention}
\end{equation}

The attention output is then routed through modality-specific feed-forward networks,
\begin{equation}
\bm{Y}^{(m)}=\bm{U}^{(m)}+\operatorname{FFN}_{m}
\left(\operatorname{LN}_{m}^{\mathrm{f}}(\bm{U}^{(m)})\right).
\label{eq:modality_ffn}
\end{equation}
Shared attention exposes interactions among CSI, geometry, and motion, while modality-specific experts preserve their statistics. The resulting fused tokens are the WWM predictive state in~\eqref{eq:world_model}.

\subsection{Shared-Encoder Predictive Training}

The shared-encoder objective trains the fused state to predict hidden and future observations.
For the token mask $\cM$ induced by a sampled realization $\mathfrak m$, the shared-encoder variables are
\begin{equation}
\bm{C}=E_{\theta}(\cO_{\bar{\cM}}),\;\bm{Z}^{+}=\sg\!\left(E_{\theta}(\cO)\right),\;
\widehat{\bm{Z}}=P_{\phi}(\bm{C},\cM),
\label{eq:shared_encoder_target}
\end{equation}
where $\sg(\cdot)$ stops the target gradient. The Prediction Loss is
\begin{equation}
\cL_{\mathrm{pred}}=
\frac{1}{|\cM|}\sum_{i\in\cM}
\left\|\widehat{\bm{z}}_i-\bm{z}^{+}_i\right\|_1.
\label{eq:prediction_loss}
\end{equation}
The Prediction Loss directly supervises missing tokens, whereas visible tokens receive little direct supervision. CSI feedback and fine-grained channel recovery also require locally readable space--time--frequency features, not only a globally coherent propagation state. We therefore add a dense Context Loss on visible CSI tokens. The Context Loss preserves local structure, while the Prediction Loss learns the visible-to-hidden propagation mapping. For row masks, let $\cM_t$ and $\cV_t$ be masked and visible temporal tubelets and let $\tau(q)$ map token $q$ to its tubelet. For kernel $\bm{K}_n$,
\begin{equation}
\lambda_{d,i}^{(n)}
=\frac{\operatorname{tr}\!\left(
\bm K_{\cM_t i}^{(n)}
(\bm K_{ii}^{(n)}+\tau_d\bm I)^{-1}
\bm K_{i\cM_t}^{(n)}\right)}
{\max\!\left\{\operatorname{tr}(\bm K_{\cM_t\cM_t}^{(n)}),
\epsilon_d\right\}},
\qquad i\in\cV_t^{(n)}.
\label{eq:em_context_relevance}
\end{equation}
The numerator in~\eqref{eq:em_context_relevance} is the covariance explained by a blockwise linear minimum mean-square error (LMMSE) predictor of the masked block from visible block $i$ under $\bm{K}_n$; the denominator normalizes this value by the masked covariance. A detailed derivation appears in Appendix~\ref{app:em_context}. Here $\tau_d>0$ stabilizes the inverse. For a normalized scalar block,~\eqref{eq:em_context_relevance} becomes
\begin{equation}
\lambda_{d,i}^{(n)}
=\frac{\sum_{m\in\cM_t^{(n)}}|[\bm K_n]_{m,i}|^2}
{|\cM_t^{(n)}|(1+\tau_d)},
\qquad 0\leq\lambda_{d,i}^{(n)}\leq1.
\label{eq:em_context_scalar}
\end{equation}
We normalize these coefficients over visible temporal blocks,
\begin{equation}
\bar\lambda_{d,i}^{(n)}
=\frac{\lambda_{d,i}^{(n)}}{\max\!\left\{
\sum_{j\in\cV_t^{(n)}}\lambda_{d,j}^{(n)},\epsilon_d\right\}},
\qquad
\widetilde\lambda_{d,q}^{(n)}
=\bar\lambda_{d,\tau(q)}^{(n)},
\label{eq:em_context_normalization}
\end{equation}
and broadcast the temporal weight to all spatial tokens in the corresponding tubelet. The Context Loss is
\begin{equation}
\begin{split}
\cL_{\mathrm{ctx}}&=
\frac{1}{\sum_{q\in\cV_{\mathrm{csi}}}
\widetilde\lambda_{d,q}+\epsilon_d}
\sum_{q\in\cV_{\mathrm{csi}}}
\widetilde\lambda_{d,q}
\frac{1}{D}\left\|\bm{c}_q-\bm{z}^{+}_q\right\|_1.
\end{split}
\label{eq:context_loss}
\end{equation}
For non-row masks, we use $w_i=d(i,\cM)^{-1/2}$. Hence, visible tokens that are more informative about the masked region receive larger weights. The term preserves local CSI detail for fine-grained reconstruction and feedback. Shared cross-modal attention can then expose these locally aligned features to the point-cloud head, while the point-cloud target provides direct geometric supervision.

Dense supervision across tokens does not by itself preserve the encoder's feature hierarchy. Deeper blocks aggregate broader propagation context, whereas earlier blocks retain more localized structure~\cite{bolya2025perceptionencoder,murlabadia2026vjepa21}. We therefore apply the Prediction Loss and Context Loss at selected encoder depths. Let $\mathcal{I}=\{\ell_1,\ldots,\ell_L\}$ be the selected depths, and let $\bm{c}^{(\ell)}$, $\bm{z}^{+(\ell)}$, and $\widehat{\bm{z}}^{(\ell)}$ denote the context, full-view stop-gradient target, and predicted tokens at depth $\ell$ after the corresponding projection. Deep self-supervision uses
\begin{equation}
\mathcal{L}_{\mathrm{pred}}^{\mathrm{ML}}
=\sum_{\ell\in\mathcal{I}}\omega_{\ell}\mathcal{L}_{\mathrm{pred}}^{(\ell)},\ \ 
\mathcal{L}_{\mathrm{ctx}}^{\mathrm{ML}}
=\sum_{\ell\in\mathcal{I}}\omega_{\ell}\mathcal{L}_{\mathrm{ctx}}^{(\ell)}.
\label{eq:deep_supervision}
\end{equation}
where $\omega_{\ell}\geq0$ and $\sum_{\ell\in\mathcal{I}}\omega_{\ell}=1$. The depth-specific terms use the same masked and visible token sets as~\eqref{eq:prediction_loss} and~\eqref{eq:context_loss}, and the final depth receives the largest weight. For notational simplicity, the multi-level quantities in~\eqref{eq:deep_supervision} are denoted by $\mathcal{L}_{\mathrm{pred}}$ and $\mathcal{L}_{\mathrm{ctx}}$ in~\eqref{prob:world_model_pretraining}. This joint supervision preserves the global predictive state and the local features needed by CSI and environment-reconstruction.

\section{Physics-Conditioned Predictive Representation Learning}
\label{sec:physics_learning}

SIGReg is designed to mitigate representation collapse, but its fixed isotropic prior cannot model temporal correlations that vary with propagation conditions. We therefore develop EM-SIGReg, a physics-conditioned extension that preserves SIGReg's anti-collapse property while aligning latent statistics with electromagnetic dynamics through kernel whitening.

\subsection{Electromagnetic Kernel and EM-SIGReg}

EM-SIGReg requires a valid conditional covariance model for the latent temporal process. We derive this covariance from the electromagnetic field rather than impose an arbitrary similarity measure. The angular-spectrum kernel in~\eqref{eq:em_angular_kernel} links carrier frequency, UE motion, and scattering directions to spatiotemporal channel correlation and provides the covariance used below.

\begin{lemma}[Validity of the propagation-conditioned electromagnetic kernel]
\label{lem:em_kernel}
For every nonnegative integrable $\nu_{\bm c}$, the finite Gram matrix generated by~\eqref{eq:em_angular_kernel} is positive semidefinite. Each spatial argument also satisfies the homogeneous vector Helmholtz equation away from sources.
\end{lemma}
\begin{IEEEproof}
The proof is given in Appendix~\ref{app:em_kernel}.
\end{IEEEproof}
The lemma shows that the kernel is a valid Helmholtz-derived covariance prior rather than an ad hoc similarity function. For scalar planar isotropic scattering,~\eqref{eq:em_angular_kernel} reduces to the Clarke--Jakes correlation~\cite{jakes1974microwave}
\begin{equation}
[\bm K_n]_{ij}=J_0\!\left(2\pi\vartheta_n|i-j|\right),
\qquad
\vartheta_n=\frac{\eta\bar v_n f_{\mathrm c,n}p_T\Delta t}{c_0},
\label{eq:jakes_kernel}
\end{equation}
where $p_T\Delta t$ is the tubelet interval and $\eta$ is an effective Doppler-spread factor. The ideal Clarke--Jakes model is recovered at $\eta=1$; for the ray-traced data, we use a fixed effective-Doppler calibration fitted only from training-set CSI lag correlations, yielding $\eta=0.97$. We add diagonal jitter and normalize the diagonal to obtain $\bm K_n$.

The resulting temporal covariance supplies the condition-dependent whitening operator for EM-SIGReg.
We adapt the LeJEPA regularizer to the WWM state. Let $\{\bm z_n\}_{n=1}^{N}\subset\R^D$ be latent samples.
SIGReg compares random unit projections $\bm a_p\in\mathbb S^{D-1}$ with a standard Gaussian~\cite{balestriero2025lejepa}. For $u_{n,p}=\bm a_p^T\bm z_n$,
\begin{equation}
\widehat\varphi_p(\omega)=\frac{1}{N}\sum_{n=1}^{N}
e^{\mathrm j\omega u_{n,p}},
\label{eq:ecf}
\end{equation}
and $\varphi_0(\omega)=e^{-\omega^2/2}$. The corresponding Epps--Pulley component is
\begin{equation}
\cL_{\mathrm{SIG}}(\bm Z)=\frac{N}{P}\sum_{p=1}^{P}
\int_{-\Omega}^{\Omega}
|\widehat\varphi_p(\omega)-\varphi_0(\omega)|^2
\varphi_0(\omega)\,\mathrm d\omega.
\label{eq:sigreg}
\end{equation}

Standard SIGReg imposes 1 marginal law for all conditions. WWM instead applies SIGReg after removing the covariance prescribed by the propagation condition. The corresponding condition-dependent reference is
\begin{equation}
\bm Z^{\mathrm{time}}\mid\bm c
\sim\cN_{T,D}(\bm0,\bm K_{\bm c},\bm I_D),
\label{eq:matrix_normal}
\end{equation}
as a conditional reference, where $\cN_{T,D}$ is a matrix-normal law and $\bm Z^{\mathrm{time}}\in\R^{T\times D}$ is spatially pooled CSI. For condition bucket $g$,
\begin{equation}
\bm K_g=\bm U_g\bm\Lambda_g\bm U_g^T,
\qquad
\bm K_{g,r}=\bm U_{g,r}\bm\Lambda_{g,r}\bm U_{g,r}^T,
\label{eq:kernel_eigendecomp}
\end{equation}
where $r$ is the smallest rank retaining fraction $\kappa$ of the kernel trace. The truncated Karhunen--Lo\`eve operator is
\begin{equation}
\bm W_g=\bm\Lambda_{g,r}^{-1/2}\bm U_{g,r}^T,
\qquad
\widetilde{\bm Z}_n=\bm W_g\bm Z_n^{\mathrm{time}}.
\label{eq:kernel_whitening}
\end{equation}

\begin{theorem}[Conditional consistency of propagation-kernel whitening]
\label{thm:kernel_consistency}
Fix a condition bucket $g$ and retained rank $r$. Let a temporal latent coordinate under the true propagation condition satisfy
$\bm z_g\sim\cN(\bm0,\bm K_g^{\star})$, and let $\bm W_g$ be the whitening operator in~\eqref{eq:kernel_whitening} constructed from the assumed kernel $\bm K_g$. Under the population SIGReg functional evaluated over all projection directions,
\begin{equation}
\mathcal L_{\mathrm{SIG}}(\bm W_g\bm z_g)=0
\quad\Longleftrightarrow\quad
\bm W_g\bm K_g^{\star}\bm W_g^T=\bm I_r.
\label{eq:kernel_consistency}
\end{equation}
For full rank $r=T$,~\eqref{eq:kernel_consistency} is equivalent to $\bm K_g^{\star}=\bm K_g$. 
Hence, a fixed whitening prior can attain zero SIGReg for every condition only when all true condition-dependent covariances share the same value. 
In particular, a fixed isotropic SIGReg prior is inconsistent whenever the temporal covariance changes with velocity, carrier frequency, or sampling interval.
\end{theorem}

\begin{IEEEproof}
The proof is given in Appendix~\ref{app:kernel_consistency}.
\end{IEEEproof}
The theorem motivates propagation-conditioned kernel whitening rather than a fixed isotropic SIGReg prior for wireless world modeling. It uses the projection-identification premise established for SIGReg in~\cite{balestriero2025lejepa}; the WWM-specific result is the conditioning of that premise on the propagation covariance. The kernel in EM-SIGReg changes with the physical conditions that determine channel evolution, so the regularizer can remain consistent across those conditions.

We do not mix condition and rank groups. For each compatible group $\mathcal I_{g,r}$,
\begin{equation}
\begin{aligned}
\cL_{\mathrm{KW}}&=\sum_{g,r}\gamma_{g,r}
\cL_{\mathrm{SIG}}(\mathcal Z_{g,r}),\\
\mathcal Z_{g,r}&=\left\{\widetilde{\bm z}_{n,:,d}:
n\in\mathcal I_{g,r},\ d=1,\ldots,D\right\},
\end{aligned}
\label{eq:kernel_whitening_loss}
\end{equation}
where $\gamma_{g,r}\geq0$ and $\sum_{g,r}\gamma_{g,r}=1$. The kernel-whitening step removes the covariance prescribed by the propagation condition before SIGReg is evaluated. This regularizer constrains the innovation distribution while retaining the condition-dependent temporal structure in the unwhitened state.

\begin{corollary}[Kernel-conditioned covariance recovery]
\label{cor:covariance_recovery}
Fix a condition group $(g,r)$ with $\bm\Lambda_{g,r}\succ\bm0$. If the population directional regularizer identifies $\widetilde{\bm z}=\bm W_g\bm z$ as $\cN(\bm0,\bm I_r)$, then
\begin{equation}
\operatorname{Cov}(\bm U_{g,r}^T\bm z\mid g)=\bm\Lambda_{g,r},
\qquad
\operatorname{Cov}(\bm\Pi_{g,r}\bm z\mid g)=\bm K_{g,r},
\label{eq:covariance_recovery}
\end{equation}
where $\bm\Pi_{g,r}=\bm U_{g,r}\bm U_{g,r}^T$.
\end{corollary}

\begin{IEEEproof}
The proof follows from Theorem~\ref{thm:kernel_consistency} and is given in Appendix~\ref{app:kernel_consistency}.
\end{IEEEproof}

Consequently, a constant or rank-deficient representation cannot satisfy the population kernel-whitening target in the retained kernel subspace. Kernel whitening controls the conditional covariance and marginal innovation law; the remaining scale, rank, and lag penalties address temporal failure modes that covariance matching alone does not exclude.

\subsection{Internal EM-SIGReg Components: EM-Tangent and Temporal-Rank}

After kernel whitening, EM-Tangent and Temporal-Rank constrain the scale and rank of latent temporal changes.
To constrain the temporal changes that remain after kernel whitening, let $\bm z_{n,t}\in\R^D$ be a spatially pooled CSI state from the fused context or predictor path. The UE trajectory gives
\begin{equation}
\begin{aligned}
\Delta\bm r_{n,t}&=\bm p_{n,t+1}-\bm p_{n,t},
v_{n,t}&=\|\Delta\bm r_{n,t}\|_2/\Delta t,\\
f_{D,n,t}^{\mathrm{spr}}&=\eta f_{\mathrm c,n}v_{n,t}/c_0.
\end{aligned}
\label{eq:em_motion_quantities}
\end{equation}
The last term is a Doppler-spread scale. We combine displacement, speed, and Doppler into the dimensionless physical change
\begin{equation}
d_{\mathrm{EM},n,t}^2=
\beta_r\left\|\frac{\Delta\bm r_{n,t}}{s_r}\right\|_2^2
+\beta_v\left(\frac{v_{n,t}}{s_v}\right)^2
+\beta_f\left(\frac{f_{D,n,t}^{\mathrm{spr}}}{s_f}\right)^2,
\label{eq:em_distance}
\end{equation}
where $s_r$, $s_v$, and $s_f$ are training-set scales. For orthonormal $\bm Q\in\R^{D\times q}$, define
\begin{equation}
\Delta\bm z_{n,t}=\bm z_{n,t+1}-\bm z_{n,t},
\qquad
e_{n,t}=\frac{1}{q}\|\bm Q^T\Delta\bm z_{n,t}\|_2^2.
\label{eq:latent_tangent_energy}
\end{equation}
EM-Tangent matches latent and physical change scales,
\begin{equation}
\cL_{\mathrm{tan}}^{\mathrm{scale}}
=\frac{1}{N_\Delta}\sum_{n,t}
\left[\log(e_{n,t}+\epsilon_t)
-\log(a_{\mathrm{em}}d_{\mathrm{EM},n,t}^2+\epsilon_t)\right]^2.
\label{eq:em_tangent_scale}
\end{equation}
Because squared energy has zero gradient at collapse, we add a vector escape term. Let $\bm\phi_{n,t}\in\R^{d_\phi}$ collect the normalized quantities in~\eqref{eq:em_motion_quantities} and fix $\bm A\in\R^{q\times d_\phi}$,
\begin{equation}
\bm u_{n,t}=\frac{\bm A\bm\phi_{n,t}}
{\|\bm A\bm\phi_{n,t}\|_2+\epsilon_t},\qquad
\bm t_{n,t}=\sqrt{qa_{\mathrm{em}}d_{\mathrm{EM},n,t}^2}\,\bm u_{n,t},
\label{eq:em_escape_target}
\end{equation}
and
\begin{equation}
\cL_{\mathrm{tan}}^{\mathrm{vec}}
=\frac{1}{N_\Delta}\sum_{n,t}
\operatorname{Huber}(\bm Q^T\Delta\bm z_{n,t}-\bm t_{n,t}).
\label{eq:em_tangent_vector}
\end{equation}

\begin{proposition}[Exclusion of constant temporal states]
\label{prop:tangent_noncollapse}
Assume $a_{\mathrm{em}}>0$, $\epsilon_t>0$, and $d_{\mathrm{EM},n,t}^2>0$ for at least one pair. A constant temporal representation has a strictly positive value for the scale component in~\eqref{eq:em_tangent_scale}. If $\bm t_{n,t}\neq\bm0$,~\eqref{eq:em_tangent_vector} also supplies a nonzero first-order escape direction at $\Delta\bm z_{n,t}=\bm0$.
\end{proposition}

\begin{IEEEproof}
The proof is given in Appendix~\ref{app:tangent_rank}.
\end{IEEEproof}

Scale matching alone permits rank-1 changes. Temporal-Rank regularization therefore stacks $\bm Q^T\Delta\bm z_{n,t}$ in $\bm D_\Delta\in\R^{M\times q}$ and penalizes deviations from an isotropic increment covariance,
\begin{equation}
\begin{aligned}
\widehat{\bm D}_{\Delta}
&=\bm D_{\Delta}-\bm 1\bm\mu^T,
\widehat{\bm C}_{\Delta}
&=\frac{1}{M}\widehat{\bm D}_{\Delta}^{T}
\widehat{\bm D}_{\Delta},
\end{aligned}
\label{eq:delta_covariance}
\end{equation}
\begin{equation}
\cL_{\Delta}^{\mathrm{cov}}
=\bigl\|\widehat{\bm C}_{\Delta}-\bm I_q\bigr\|_F^2,
\end{equation}
\begin{equation}
\cL_{\mathrm{TR}}
=\lambda_{\mathrm{cov}}\cL_{\Delta}^{\mathrm{cov}}
+\lambda_{\Delta\mathrm{sig}}\,
\cL_{\mathrm{SIG}}\!\bigl(\operatorname{Whiten}(\widehat{\bm D}_{\Delta})\bigr).
\label{eq:temporal_rank}
\end{equation}
where $\lambda_{\mathrm{cov}},\lambda_{\Delta\mathrm{sig}}\geq0$ balance covariance matching and increment-distribution regularization, respectively.

If $\operatorname{rank}(\widehat{\bm C}_\Delta)\leq k<q$, the temporal-rank covariance term obeys $\cL_\Delta^{\mathrm{cov}}\geq q-k$.
Thus, a rank-1 temporal change has value at least $q-1$. The derivation is given in Appendix~\ref{app:tangent_rank}. The scale and rank terms constrain latent increments in Euclidean coordinates.

\begin{figure}[!t]
    \centering
    \includegraphics[width=1.0\columnwidth]{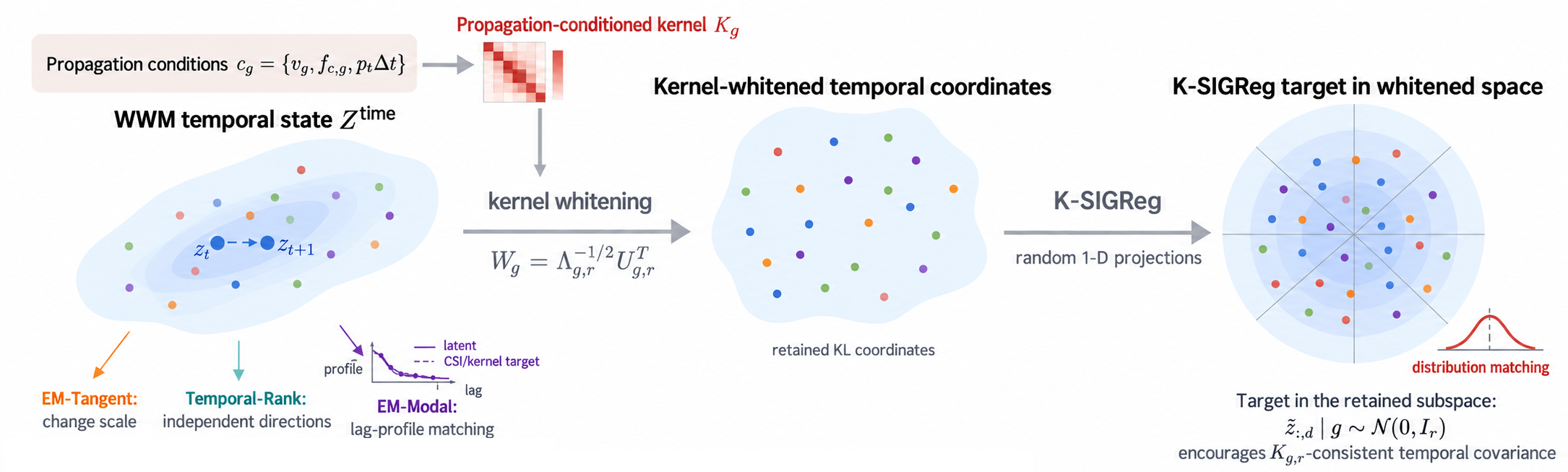}
    \caption{Schematic diagram of EM-SIGReg.}
    \label{fig:emsigreg}
\end{figure}

\subsection{Internal EM-SIGReg Component: Lag-Domain Matching}

The lag-domain component connects latent increments to measured channel dynamics.
Short CSI sequences give noisy or aliased Doppler spectra. We therefore compare lag-domain correlation instead of estimating a spectrum directly. For CSI $h_{n,t,a,f}$ and $\ell\in\mathcal L=\{1,\ldots,L_\tau\}$,
\begin{equation}
\rho_n^{\mathrm{CSI}}(\ell)=
\frac{\operatorname{Re}\sum_{t,a,f}
h_{n,t+\ell,a,f}h_{n,t,a,f}^{*}}
{\sum_{t,a,f}|h_{n,t,a,f}|^2+\epsilon_m}.
\label{eq:csi_lag_correlation}
\end{equation}
Smoothing $|\rho_n^{\mathrm{CSI}}(\ell)|$ with a floor gives $p_n^{\mathrm{CSI}}$; the same operation on $|[\bm K_n]_{t,t+\ell}|$ gives $p_n^K$. The target is
\begin{equation}
p_n^\star(\ell)=(1-\gamma_n)p_n^K(\ell)
+\gamma_n p_n^{\mathrm{CSI}}(\ell),
\gamma_n=\frac{n_{\mathrm{eff},n}}
{n_{\mathrm{eff},n}+\tau_m}.
\label{eq:modal_target}
\end{equation}
where $n_{\mathrm{eff},n}$ counts usable antenna--frequency--lag terms and target statistics use stopped gradients. For $\bm q_{n,t}=\bm W_m\bm z_{n,t}\in\R^{d_m}$, the latent correlation and energy profile are
\begin{align}
\widehat\rho_n(\ell)
&=\frac{\left|\frac{1}{(T-\ell)d_m}
\sum_{t=1}^{T-\ell}\langle\bm q_{n,t+\ell},\bm q_{n,t}\rangle\right|}
{\frac{1}{Td_m}\sum_t\|\bm q_{n,t}\|_2^2+\epsilon_m},
\label{eq:latent_lag_correlation}\\
\widehat p_n(\ell)
&=\frac{\widehat\rho_n(\ell)^2+\epsilon_m}
{\sum_{k\in\mathcal L}(\widehat\rho_n(k)^2+\epsilon_m)}.
\label{eq:latent_lag_profile}
\end{align}
The EM-Modal component is
\begin{equation}
\cL_{\mathrm{modal}}=\frac{1}{N}\sum_n
D_{\mathrm{KL}}(p_n^\star\|\widehat p_n).
\label{eq:em_modal_loss}
\end{equation}

When $p_n^\star$ is nonuniform, a zero-energy latent sequence produces a uniform $\widehat p_n$ and incurs a strictly positive KL loss. Thus kernel whitening, EM-Tangent, Temporal-Rank, and EM-Modal remain components of EM-SIGReg rather than separate top-level losses. Their roles are complementary: kernel whitening sets the conditional covariance and innovation distribution, EM-Tangent sets the change scale, Temporal-Rank preserves independent directions, and EM-Modal matches the observed lag structure.

Fig.~\ref{fig:emsigreg} summarizes the kernel-whitening path and the complementary EM-SIGReg components. We collect these internal constraints into the EM-SIGReg term used in~\eqref{prob:world_model_pretraining},
\begin{equation}
\begin{split}
\cL_{\mathrm{EM\text{-}SIGReg}}={}&\lambda_{\mathrm{tan}}
(\cL_{\mathrm{tan}}^{\mathrm{scale}}
+\lambda_{\mathrm{vec}}\cL_{\mathrm{tan}}^{\mathrm{vec}})
+\lambda_{\mathrm{TR}}\cL_{\mathrm{TR}}\\
&+\lambda_{\mathrm{modal}}\cL_{\mathrm{modal}}
+\lambda_{\mathrm{KW}}\cL_{\mathrm{KW}}.
\end{split}
\label{eq:em_sigreg_objective}
\end{equation}
where $\lambda_{\mathrm{tan}},\lambda_{\mathrm{TR}},\lambda_{\mathrm{modal}},\lambda_{\mathrm{KW}}\geq0$ weight EM-Tangent, Temporal-Rank, EM-Modal, and kernel whitening, respectively, and $\lambda_{\mathrm{vec}}\geq0$ balances the vector component within EM-Tangent.

\subsection{Interfaces to Downstream Physical-Layer Tasks}
\label{sec:downstream}

Solving~\eqref{prob:world_model_pretraining} produces the WWM encoder, whose predictive state is reused through lightweight readout heads. Let $\Theta^{\star}$ solve~\eqref{prob:world_model_pretraining}, and let $F_{\Theta^{\star}}(\mathcal O)$ denote the predictive state for observation $\mathcal O$. For task $r$, with $(\mathcal{O}^{(r)}_n,\bm{y}^{(r)}_n)\sim\mathcal{D}_r$ and head $g_{\omega_r}$, frozen adaptation solves
\begin{equation}
\underset{\omega_r}{\operatorname{minimize}}\quad
\mathbb{E}_{(\mathcal{O}^{(r)},\bm{y}^{(r)})\sim\mathcal{D}_r}
\left[
\ell_r\!\left(
g_{\omega_r}\!\left(F_{\Theta^{\star}}(\mathcal{O}^{(r)})\right),
\bm{y}^{(r)}
\right)
\right],
\label{prob:frozen_adaptation}
\end{equation}
with $\Theta^{\star}$ fixed. All learned downstream results use this frozen-backbone protocol.

\subsubsection{Channel Prediction}
The channel-prediction head maps the WWM state from visible CSI to future channel coefficients. A decoder $g_{\omega_{\mathrm{cp}}}$ produces $\widehat{\bm{H}}_{T_{\mathrm{c}}+1:T_{\mathrm{c}}+T_{\mathrm{p}}}$ by minimizing
\begin{equation}
\underset{\omega_{\mathrm{cp}}}{\operatorname{minimize}}\quad
\mathbb{E}_{\mathcal{D}_{\mathrm{cp}}}
\left[
\ell_{\mathrm{cp}}\!\left(
g_{\omega_{\mathrm{cp}}}\!\left(
F_{\Theta^{\star}}(\mathcal{O}_{1:T_{\mathrm{c}}})
\right),
\bm{H}_{T_{\mathrm{c}}+1:T_{\mathrm{c}}+T_{\mathrm{p}}}
\right)
\right].
\label{prob:channel_prediction}
\end{equation}
\subsubsection{CSI Compression and Feedback}
For CSI feedback, a lightweight compressor quantizes the WWM state and a decoder reconstructs the channel. Let $e_{\omega_e}$ and $d_{\omega_d}$ be the compressor and decoder, respectively, and let $Q_B$ be a $B$-bit quantizer. For visible $\mathcal{O}^{\mathrm{fb}}_n$,
$\bm{b}_n=Q_B\!\left(e_{\omega_e}
\left(F_{\Theta^{\star}}(\mathcal{O}^{\mathrm{fb}}_n)\right)\right)$.
The feedback parameters are obtained from,
\begin{subequations}
\begin{align}
\underset{\omega_e,\omega_d}{\operatorname{minimize}}\quad
&\mathbb{E}_{\mathcal{D}_{\mathrm{fb}}}
\left[
\ell_{\mathrm{fb}}\!\left(
 d_{\omega_d}(\bm{b}_n),\bm{H}_n\right)
\right]
\label{prob:feedback}
\\
&\operatorname{len}(\bm{b}_n)\leq B, \ \ 
\Theta=\Theta^{\star}
\label{con:feedback_backbone}
\end{align}
\end{subequations}
\subsubsection{Cross-Band Beam Prediction}
The beam-prediction head reads directional information from the WWM state. Let $\mathcal{W}=\{\bm{w}_1,\ldots,\bm{w}_{N_b}\}$ be the target codebook and define the optimal beam label as
\begin{equation}
b^{\star}=\arg\max_{b\in\{1,\ldots,N_b\}}
\left|\bm{h}_{\mathrm{hf}}^{H}\bm{w}_{b}\right|^2.
\label{eq:beam_label}
\end{equation}
For the low-band state $\bm{u}^{\mathrm{lb}}_n=F_{\Theta^{\star}}(\mathcal{O}^{\mathrm{lb}}_n)$, we optimize the trainable beam head with
\begin{equation}
\underset{\omega_b}{\operatorname{minimize}}\quad
\mathbb{E}_{\mathcal{D}_{\mathrm{beam}}}
\left[-\log p_{\omega_b}\!\left(
 b^{\star}_n\mid\bm{u}^{\mathrm{lb}}_n\right)\right],
\label{prob:beam_selection}
\end{equation}
with fixed $\Theta^{\star}$; only this lightweight head is updated during downstream adaptation, as for the other task interfaces.

\subsubsection{User Localization}
For localization, only CSI is supplied at inference; trajectory and point-cloud tokens are withheld. Let $\mathcal{O}^{\mathrm{loc}}_n=(\bm{Y}_n,\varnothing,\varnothing)$. The operator $\operatorname{Pool}_{\mathrm{CSI}}$ averages the CSI tokens within the 8 context-time groups used by the localization cache. A trainable projector converts the pooled tokens into a normalized 256-D fingerprint and is fitted with pairwise metric supervision,
{\footnotesize
\begin{equation}
\begin{aligned}
\bm u_n&=\Pi_{\omega_{\ell}}\!\left(\operatorname{Pool}_{\mathrm{CSI}}\!\left(F_{\Theta^{\star}}(\mathcal{O}^{\mathrm{loc}}_n)\right)\right),\quad
\bm f_n=\frac{\bm u_n}{\|\bm u_n\|_2}\in\R^{256},\\
\omega_{\ell}^{\star}&=\arg\min_{\omega_{\ell}}\ \mathbb{E}_{(n,j)\sim\mathcal{P}_{\mathrm{loc}}}
\left[\ell_{\mathrm{met}}\!\left(\|\bm f_n-\bm f_j\|_2,\|\bm q_n-\bm q_j\|_2\right)\right],\\
j_n^{\star}&=\arg\min_{j\in\mathcal{B}_b}\ \|\bm f_n-\bm f_j\|_2,\quad
\widehat{\bm q}_n=\bm q_{j_n^{\star}}\in\R^2,\quad
e_n=\|\widehat{\bm q}_n-\bm q_n\|_2 .
\end{aligned}
\label{prob:localization}
\end{equation}
}
Here $\mathcal{P}_{\mathrm{loc}}$ is the set of training pairs, $\mathcal{B}_b$ contains only training fingerprints for serving BS $b$, and $\bm q_n$ is the horizontal position label; query samples are never inserted into the database, and the WWM backbone remains fixed.

\subsubsection{Wireless Environment Reconstruction}
The environment-reconstruction head uses a multimodal channel fingerprint formed by CSI and the corresponding UE trajectory. Let $\mathcal{O}^{\mathrm{fp}}_n=(\bm{Y}_{n,1:T_{\mathrm c}},\bm{R}_{n,1:T_{\mathrm c}},\varnothing)$ denote this input with the point cloud withheld. The WWM predicts the missing point-cloud codes,
\begin{equation}
\widehat{\bm{Z}}^{(\mathrm{pc})}_n
=P_{\phi}\!\left(
 E_{\theta}(\mathcal{O}^{\mathrm{fp}}_n),
\mathcal{M}_{\mathrm{P}}
\right),
\ \ 
\widehat{\mathcal{P}}_n
=D_{\mathrm{pD}}\!\left(\widehat{\bm{Z}}^{(\mathrm{pc})}_n\right),
\label{eq:environment_reconstruction}
\end{equation}
where $\mathcal{M}_{\mathrm P}$ masks the point-cloud tokens and $D_{\mathrm{pD}}$ is the decoder of the pretrained Point-dVAE. The point-set output $\widehat{\mathcal{P}}_n$ is reconstructed from the WWM-predicted geometric representation rather than directly from CSI values.

\section{Multimodal Dataset and Evaluation Methodology}
\label{sec:dataset}

\subsection{Dataset Construction and Preprocessing}

\begin{figure*}[!t]
\centering
% Retain the original subfigure letters (b)--(d) after removing (a), (e), and (f).
\setcounter{subfigure}{1}
\subfloat[Blender refinement\label{fig:dataset-generation-b}]{%
  \includegraphics[height=0.270\textwidth]{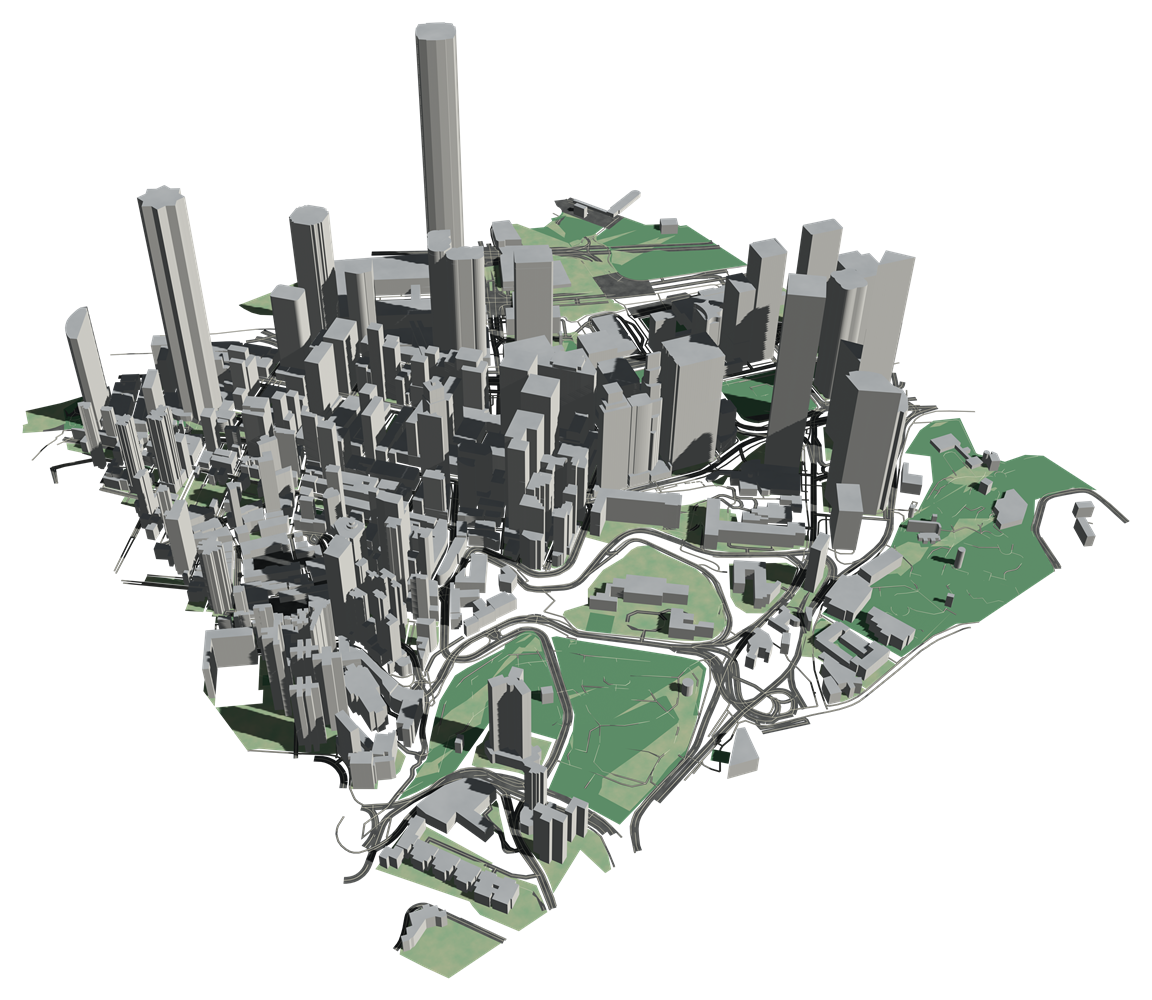}}\hfill
\subfloat[Point cloud\label{fig:dataset-generation-c}]{%
  \includegraphics[height=0.270\textwidth]{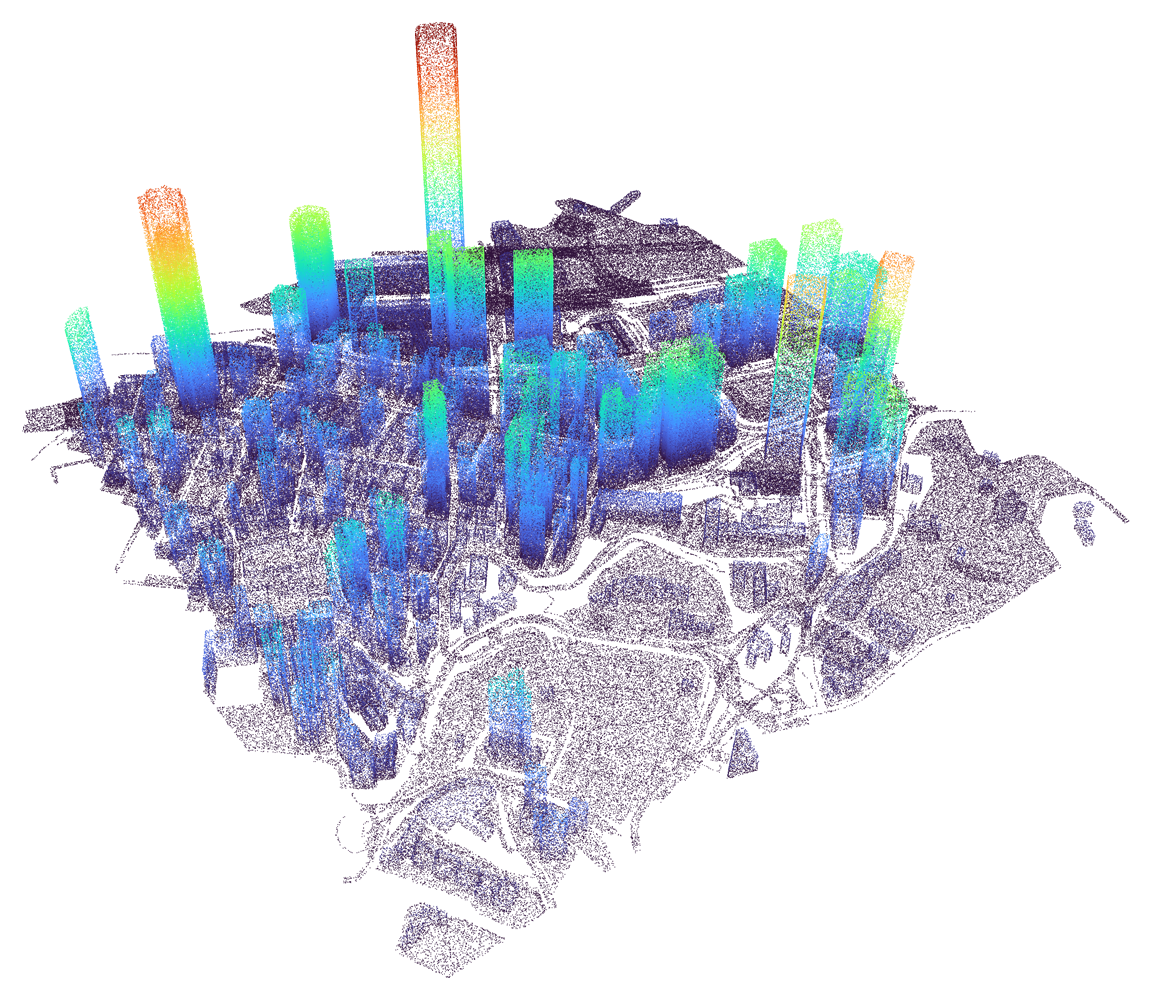}}\hfill
\subfloat[BS/UE placement\label{fig:dataset-generation-d}]{%
  \includegraphics[height=0.280\textwidth]{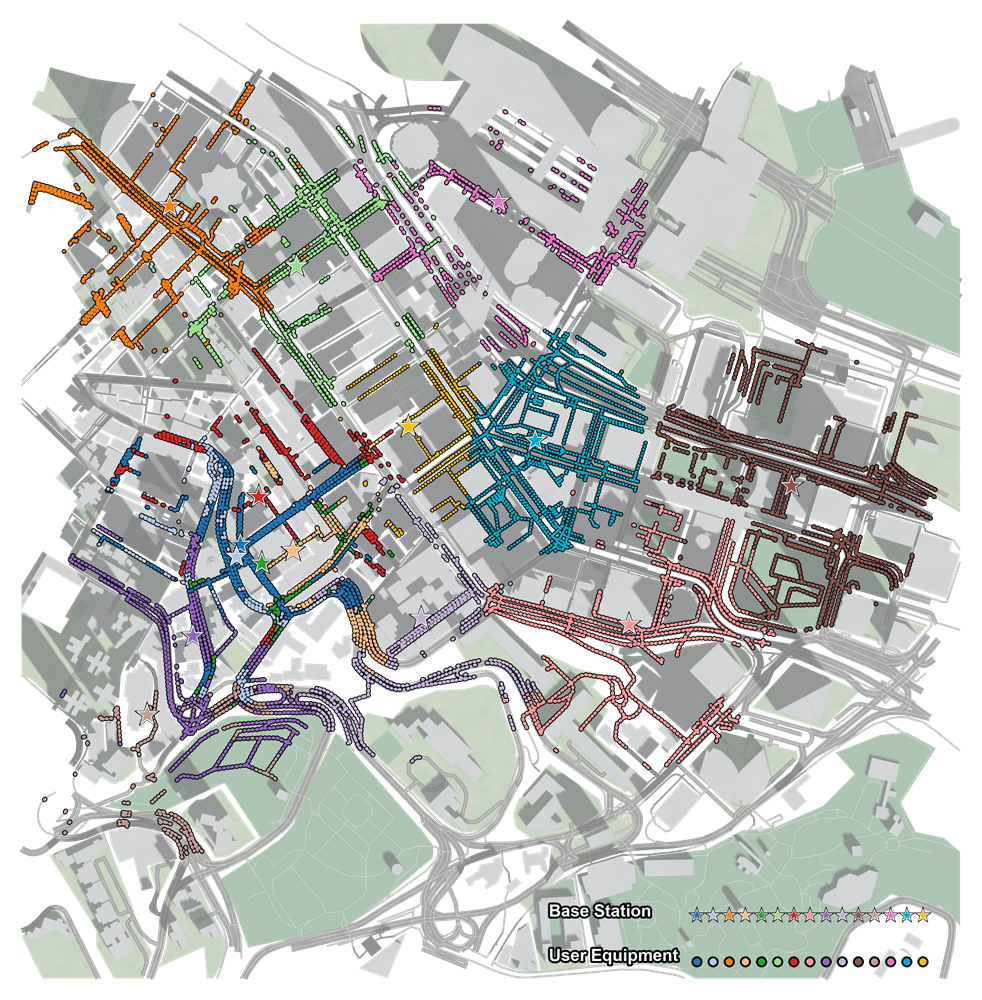}}\hfill
\caption{Multimodal wireless dataset construction workflow.}
\label{fig:dataset-generation}
\end{figure*}

The preceding formulation requires geometry, mobility, and channel observations for each propagation sample. Following the ray-traced multimodal data construction in~\cite{chen2026wwm}, we co-generate these observations across 8 dense urban districts in a common coordinate system: Beijing Dashilar--Qianmen, Chicago Loop, Hong Kong Central, Shanghai Nanjing Road, Singapore CBD, Tokyo Shinjuku, Wall Street, and Frankfurt Bankenviertel. OpenStreetMap supplies footprints, roads, and open areas; refined meshes are then used for ray tracing~\cite{haklay2008openstreetmap}. 
Each city point cloud contains $10^6$ triangle-area-weighted semantic points, and BS positions, UE trajectories, and channels share the coordinate frame. Sionna RT generates the frequency-selective MIMO channels~\cite{hoydis2023sionnart}. 
The default setup is 3.5~GHz, 96 subcarriers at 15~kHz, a $4\times4$ BS with 2 polarizations (32 ports), a $1\times2$ UE with 2 polarizations (4 ports), and 20 frames at 5~ms intervals, with line of sight, 3rd-order reflections, and diffraction. 
Fig.~\ref{fig:dataset-generation} summarizes this geometry--mobility--channel construction.

The generated records are next converted to the CSI tensor required by the WWM encoder. The 96 complex coefficients are averaged into 8 12-subcarrier subbands. After splitting real and imaginary parts, the UE-port/subband axis is stored in port-major order, with the subband index varying fastest, and the input has the form $\bm{Y}\in\R^{C_{\mathrm{ri}}\times T\times N_{\mathrm{t}}\times (N_{\mathrm{r}}K)}$.
The last 2 dimensions encode the 32 BS ports and the 32 UE-port/subband combinations.  Accepted CSI is divided by the 16-frame context RMS $R_{\mathrm{ctx}}$, and each real coefficient $x$ is transformed as
\(\widetilde{x}=\operatorname{sign}(x)\log(1+|x|)\).
Global mean/variance and standardized $\log_{10}(R_{\mathrm{ctx}})$ are fitted on the training split and reused for testing, so the same transform is applied to every downstream protocol.

\subsection{Data Splits and Evaluation Protocol}

\begin{table*}[!t]
\caption{Dataset Splits and Intended Generalization Axes}
\label{tab:dataset_splits}
\centering
\setlength{\tabcolsep}{2pt}
\renewcommand{\arraystretch}{1.20}
\footnotesize
\begin{tabular*}{\textwidth}{@{\extracolsep{\fill}}
>{\raggedright\arraybackslash}p{0.14\textwidth}
>{\raggedright\arraybackslash}p{0.30\textwidth}
>{\raggedright\arraybackslash}p{0.13\textwidth}
>{\centering\arraybackslash}p{0.09\textwidth}
>{\centering\arraybackslash}p{0.10\textwidth}
>{\raggedright\arraybackslash}p{0.20\textwidth}@{}}
\toprule
Split & Cities or scenarios & Carrier / SCS & Speed (km/h) & Samples & Purpose \\
\midrule
Training & \tablecell{7-city pretraining pool;}{Singapore CBD for downstream adaptation} & 3.5~GHz / 15~kHz & 5, 30, 60 & 163,499 PT; 23,955 DA & \tablecell{Pretraining and}{downstream adaptation} \\
\addlinespace[1pt]
In-domain & \tablecell{Singapore CBD;}{file-disjoint scenarios} & 3.5~GHz / 15~kHz & 5, 30, 60 & 2,454 & \tablecell{Selection and source-domain}{evaluation} \\
\addlinespace[1pt]
Zero-shot city & Frankfurt Bankenviertel & 3.5~GHz / 15~kHz & 5, 30, 60 & 8,314 & Unseen-city transfer \\
\addlinespace[1pt]
Zero-shot speed & Singapore CBD; held-out speeds & 3.5~GHz / 15~kHz & 40, 80 & 8,444 & Velocity extrapolation \\
\addlinespace[1pt]
Zero-shot frequency & \tablecell{Matched Singapore and}{Frankfurt trajectories} & \tablecell{2.6~GHz / 15~kHz;}{6.0~GHz / 60~kHz} & 5, 30, 60 & 6696 & Carrier and numerology transfer \\
\bottomrule
\end{tabular*}
\vspace{1mm}

\parbox{\textwidth}{\scriptsize PT and DA denote pretraining and downstream adaptation, respectively. The 7 pretraining cities are Beijing, Chicago, Hong Kong, New York, Shanghai, Singapore, and Tokyo.}
\end{table*}

Table~\ref{tab:dataset_splits} turns the generated records into 1 source split and 3 zero-shot axes. Filtering retains 163,499 of 218,954 raw samples; heads use 23,955 Singapore samples, while 40/80~km/h and paired 2.6/6.0-GHz trajectories are held out.
These fixed splits are used for all methods. 
All methods share preprocessing and targets. 
The baselines are PAD~\cite{yin2020pad}, LSTM, Transformer~\cite{jiang2022transformer}, 3D ResNet-50, LLM4CP~\cite{liu2024llm4cp}, WiFo~\cite{liu2025wifo}, CSI-Mixer2, QCR-Net~\cite{zhang2024qcrnet}, and WiFo-CF~\cite{WiFo_CF}; unavailable models are retrained on the same cache. 
The ablation sequence jointly removes Dense Predictive Loss and Deep Self-Supervision, then replaces EM-SIGReg with condition-independent SIGReg, and finally removes the pretrained backbone.

\section{Numerical Results}
\label{sec:results}

Using common targets and splits, this section evaluates the five WWM interfaces with the pretrained backbone frozen and only the corresponding lightweight heads trained. 
Zero-shot samples are never used for selection; lower NMSE and higher SGCS are better. Here, SGCS denotes the SVD-based generalized cosine similarity~\cite{chen2026wwm}. At each evaluated time step, let $\widehat{\bm H}_k$ and $\bm H_k$ be the predicted and target CSI matrices for subcarrier or subband $k$, with dominant right singular vectors $\widehat{\bm v}_k$ and $\bm v_k$. Their singular value decompositions are written as $\widehat{\bm H}_k=\widehat{\bm U}_k\widehat{\bm\Sigma}_k\widehat{\bm V}_k^{H}$ and $\bm H_k=\bm U_k\bm\Sigma_k\bm V_k^{H}$.
We compute the SVD-based generalized cosine similarity as $\operatorname{SGCS}(\widehat{\bm H},\bm H)=\frac{1}{K}\sum_{k=1}^{K}\frac{\left|\widehat{\bm v}_k^{H}\bm v_k\right|}{\|\widehat{\bm v}_k\|_2\,\|\bm v_k\|_2}$, which measures the preservation of the dominant spatial directions across the antenna and frequency, and therefore reflects beamforming-relevant CSI structure. 
NMSE complements SGCS by measuring elementwise reconstruction error. 
The WWM token width is $D=384$. Its encoder and predictor each contain 12 blocks with 6 attention heads and a feed-forward expansion ratio of 4.

\subsection{CSI Prediction}

\begin{figure*}[!t]
    \centering
    \subfloat[In-domain]{\includegraphics[width=0.245\textwidth]{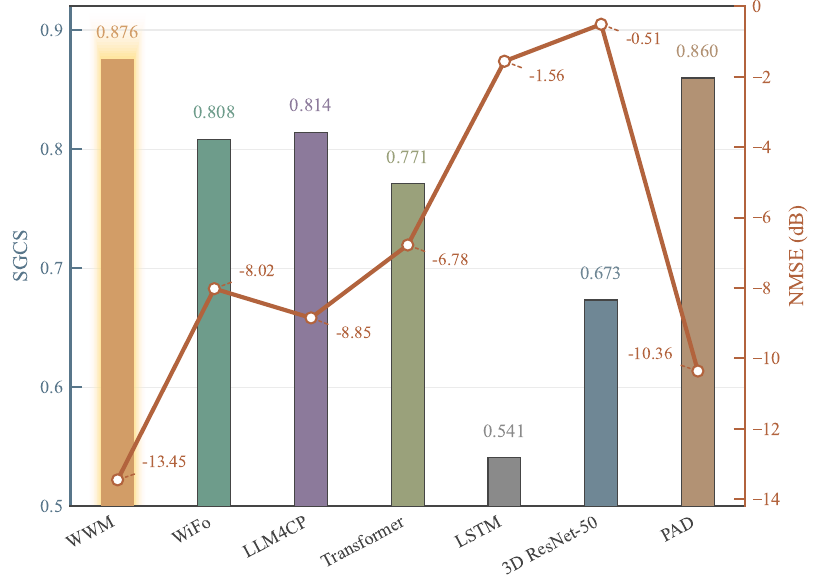}\label{fig:csi_time_indomain}}\hfill
    \subfloat[Zero-shot speed]{\includegraphics[width=0.245\textwidth]{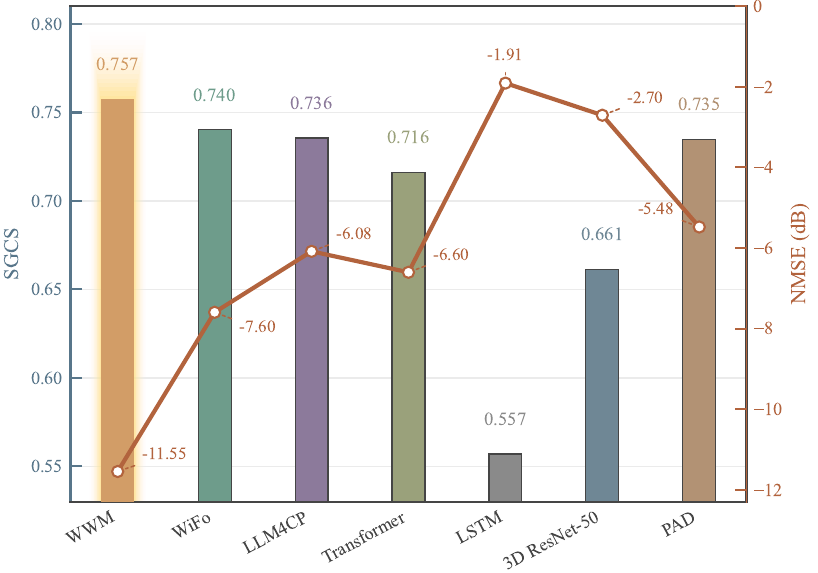}\label{fig:csi_time_speed}}\hfill
    \subfloat[Zero-shot city]{\includegraphics[width=0.245\textwidth]{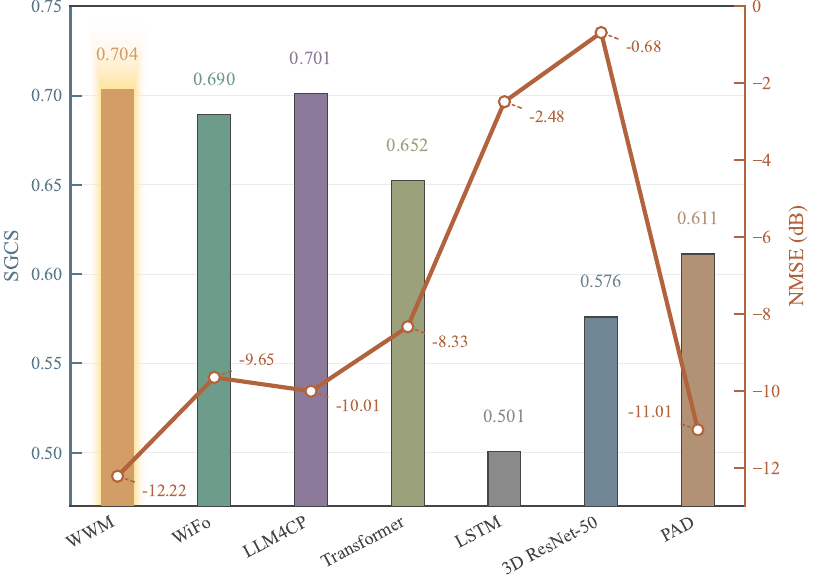}\label{fig:csi_time_city}}\hfill
    \subfloat[Zero-shot frequency]{\includegraphics[width=0.245\textwidth]{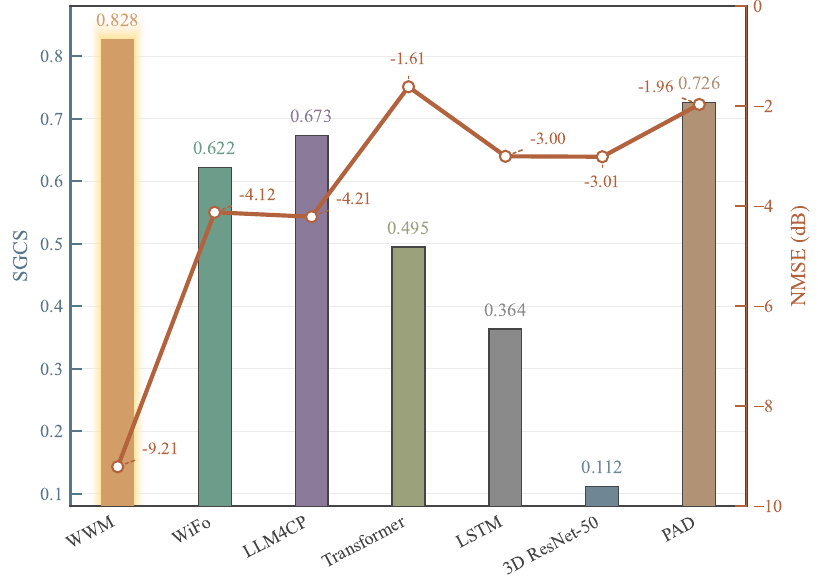}\label{fig:csi_time_frequency}}
    \caption{Temporal CSI prediction under in-domain and zero-shot evaluation.}
    \label{fig:csi_time_prediction}
\end{figure*}

\begin{figure*}[t]
    \centering
    \subfloat[In-domain]{\includegraphics[width=0.3\textwidth]{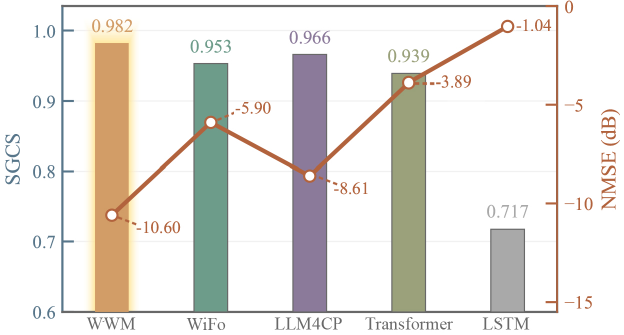}\label{fig:csi_freq_indomain}}\hfill
    \subfloat[Zero-shot city]{\includegraphics[width=0.3\textwidth]{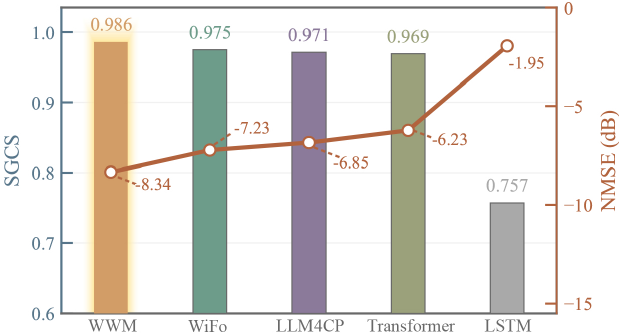}\label{fig:csi_freq_city}}\hfill
    \subfloat[Zero-shot speed]{\includegraphics[width=0.3\textwidth]{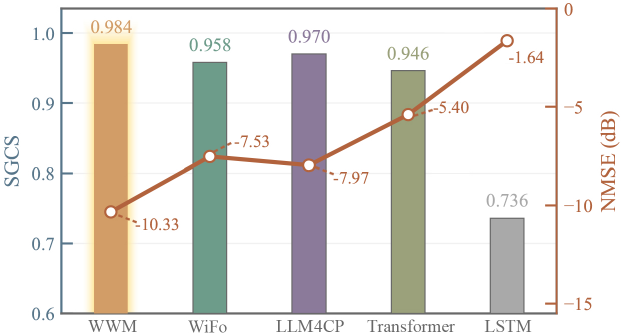}\label{fig:csi_freq_speed}}
    \caption{Port/subband-axis CSI completion under in-domain and transfer evaluation.}
    \label{fig:csi_frequency_prediction}
\end{figure*}

Fig.~\ref{fig:csi_time_prediction} shows the best SGCS/NMSE for WWM in all 4 conditions: 0.876/$-13.45$~dB in-domain versus 0.814/$-8.85$~dB for LLM4CP, and 0.757/$-11.55$~dB at unseen speeds versus 0.740/$-7.60$~dB for WiFo. We next evaluate port/subband-axis completion. After the 96-to-8 subband transform, the port-major index is $i=(r_{\mathrm u}-1)N_{\rm sb}+k$, $r_{\mathrm u}=1,\ldots,N_{\rm r}$, $k=1,\ldots,N_{\rm sb}$, with $N_{\rm sb}=8$. Thus, entries 1--16 contain the first 2 UE ports across all subbands and predict entries 17--32; this is not contiguous low-to-high-subband prediction. PAD is excluded because it extrapolates only in time.
Fig.~\ref{fig:csi_frequency_prediction} again gives WWM the best metrics: $-10.60$~dB in-domain, 1.99~dB below LLM4CP, with gains of 1.11~dB over WiFo in the unseen-city split and 2.36~dB over LLM4CP in the unseen-speed split.

The consistent gains on the zero-shot city and speed splits further suggest that the learned predictive representation transfers beyond the source-domain channel statistics.

\subsection{CSI Compression and Feedback}
 
\begin{figure*}[!t]
    \centering
    \subfloat[In-domain]{\includegraphics[width=0.326\textwidth]{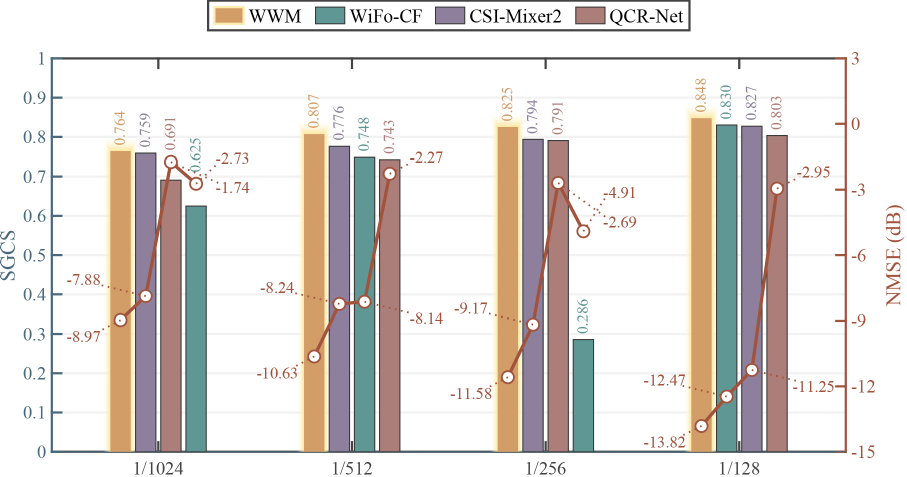}\label{fig:csi_feedback_indomain}}\hfill
    \subfloat[Zero-shot speed]{\includegraphics[width=0.326\textwidth]{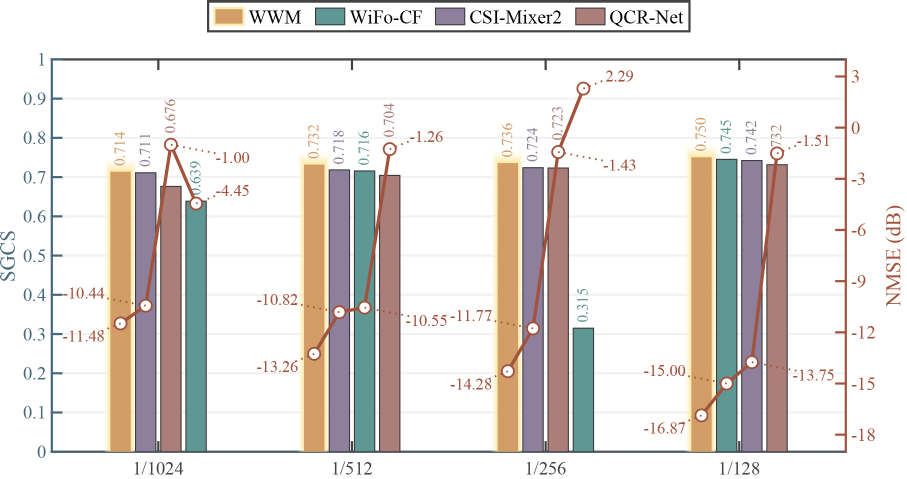}\label{fig:csi_feedback_speed}}\hfill
    \subfloat[Zero-shot city]{\includegraphics[width=0.326\textwidth]{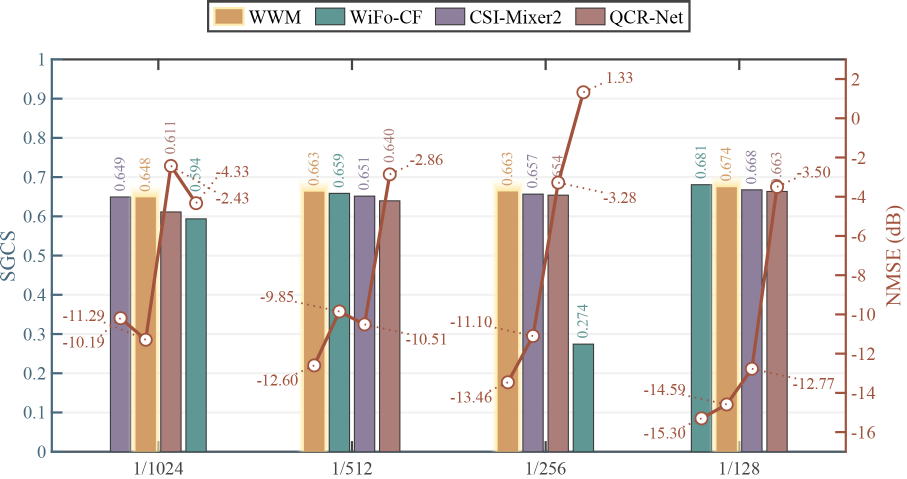}\label{fig:csi_feedback_city}}
    \caption{CSI feedback under equal bit budgets in the in-domain and zero-shot tests.}
    \label{fig:csi_feedback}
\end{figure*}

The protocol uses a fixed short temporal block from each sample as the feedback block, with budgets of 128--1024 bits ($1/1024$--$1/128$), 4-bit quantization, a shared temporal cache, and equal budgets. 
Baselines are CSI-Mixer2, QCR-Net~\cite{zhang2024qcrnet}, and WiFo-CF~\cite{WiFo_CF}.
Fig.~\ref{fig:csi_feedback} compares in-domain, unseen-speed, and unseen-city tests. 
WWM obtains the highest SGCS in 10 of the 12 split--budget cases and remains within 0.007 of the best result in the other two. 
At 128 bits, WWM reaches SGCS values of 0.7639, 0.7137, and 0.6741 in the in-domain, unseen-speed, and unseen-city tests, respectively.

\subsection{Beam Prediction and Localization}

\subsubsection{Cross-Frequency Beam Prediction}

\begin{figure}[!t]
    \centering
    \includegraphics[width=0.90\columnwidth]{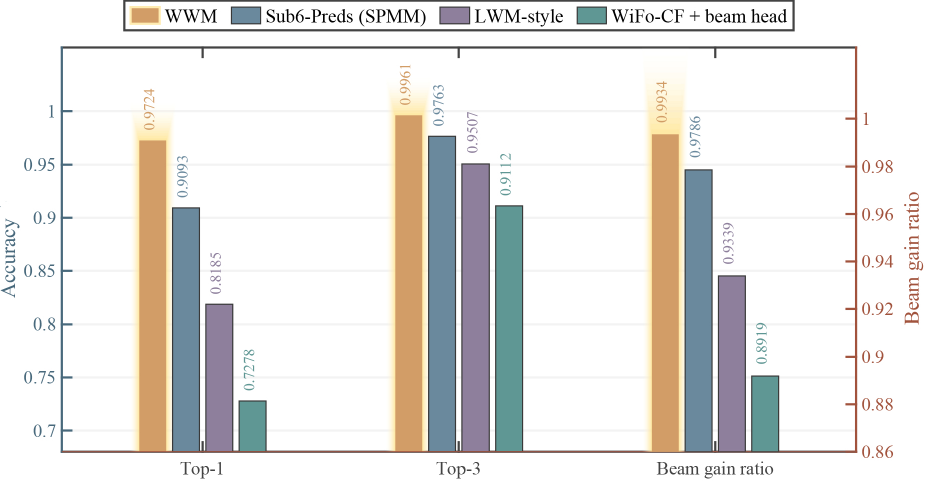}
    \caption{Cross-frequency beam prediction with the WWM backbone.}
    \label{fig:beam_selection_results}
\end{figure}

Source CSI is at 2.6~GHz/15~kHz, and target beams are evaluated at 6.0~GHz/60~kHz. We instantiate the 3GPP Type-I single-panel codebook specified in TS 38.214, Clause 5.2.2.2.1~\cite{3gpp2022ts38214}. With $(N_1,N_2)=(4,4)$ for the panel dimensions, $(O_1,O_2)=(4,4)$ for oversampling, and four co-phases, the resulting codebook contains $4N_1N_2O_1O_2=1024$ candidate beams.
Baselines are Sub6-Preds~\cite{alrabeiah2020beam}, LWM~\cite{alikhani2025lwm}, and frozen WiFo-CF~\cite{WiFo_CF}.
The frozen WWM backbone encodes the source-band CSI, and the lightweight trainable beam head predicts the target high-frequency Type-I codebook label. Fig.~\ref{fig:beam_selection_results} reports Top-1/Top-3 accuracies of 0.9724/0.9961 and a gain ratio of 0.9934, versus 0.9093 Top-1 for Sub6-Preds.

\subsubsection{CSI-Based Localization}

\begin{figure}[!t]
    \centering
    \includegraphics[width=0.90\columnwidth]{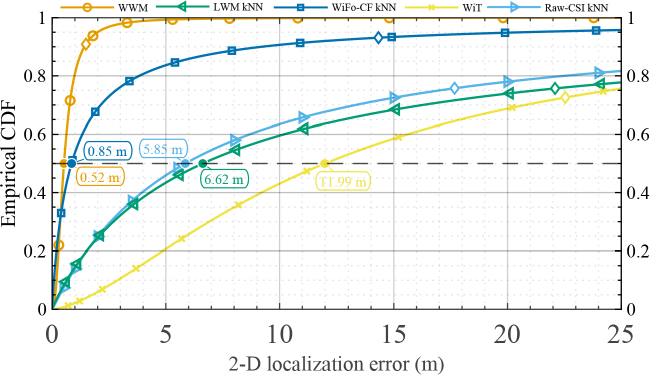}
    \caption{CDF of the in-domain 2-D localization error.}
    \label{fig:localization_indomain}
    \vspace{1ex}
    \includegraphics[width=0.90\columnwidth]{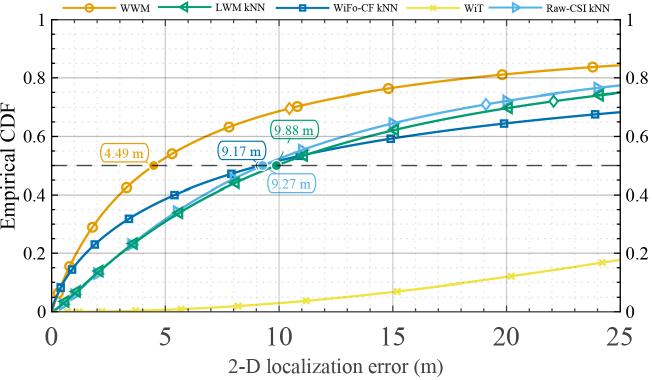}
    \caption{CDF of the zero-shot-speed 2-D localization error.}
    \label{fig:localization_speed}
\end{figure}

The deployment protocol follows~\eqref{prob:localization}: only CSI is supplied, while trajectory and point-cloud tokens are withheld. Eight temporal groups form the 256-D unit fingerprint, which is matched by 1-NN in a per-BS database. We compare raw CSI, WiFo-CF~\cite{WiFo_CF}, LWM~\cite{alikhani2025lwm}, and WiT~\cite{salihu2022localization}.
Figs.~\ref{fig:localization_indomain} and~\ref{fig:localization_speed} show that WWM achieves mean/median errors of 1.486/0.521~m in-domain and 10.452/4.486~m at unseen speeds. Together, these results demonstrate learned beam prediction and CSI localization with the same frozen WWM backbone.

\subsection{Wireless Environment Reconstruction}
\label{sec:pointcloud}

\begin{figure}[!t]
    \centering
    \subfloat[CD-L1 and $F@2$~m]{%
        \includegraphics[height=0.34\columnwidth,keepaspectratio]{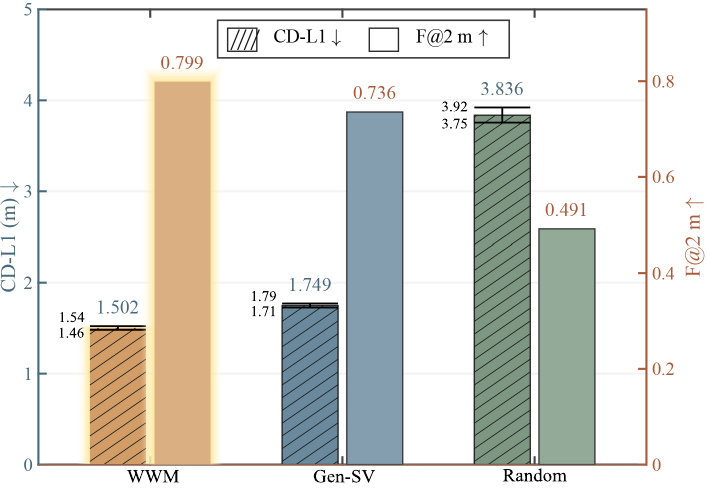}%
        \label{fig:pointcloud_metrics}}
    \subfloat[Empirical CDF of CD-L1]{%
        \includegraphics[height=0.34\columnwidth,keepaspectratio]{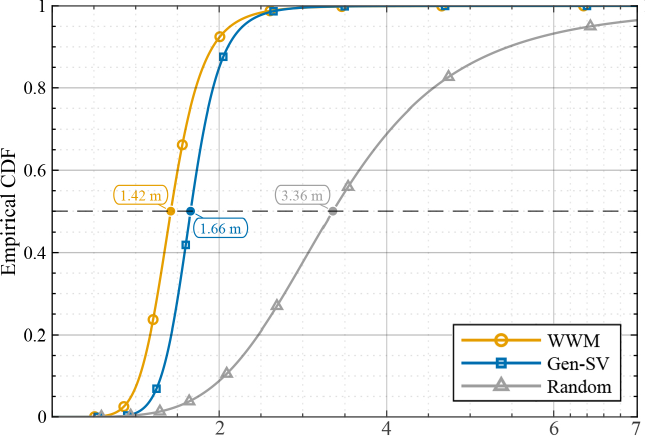}%
        \label{fig:pointcloud_cdf}}
    \caption{Quantitative comparison of wireless environment reconstruction.}
    \label{fig:pointcloud_quantitative}
\end{figure}

\begin{figure}[!t]
    \centering
    \includegraphics[width=1.0\columnwidth]{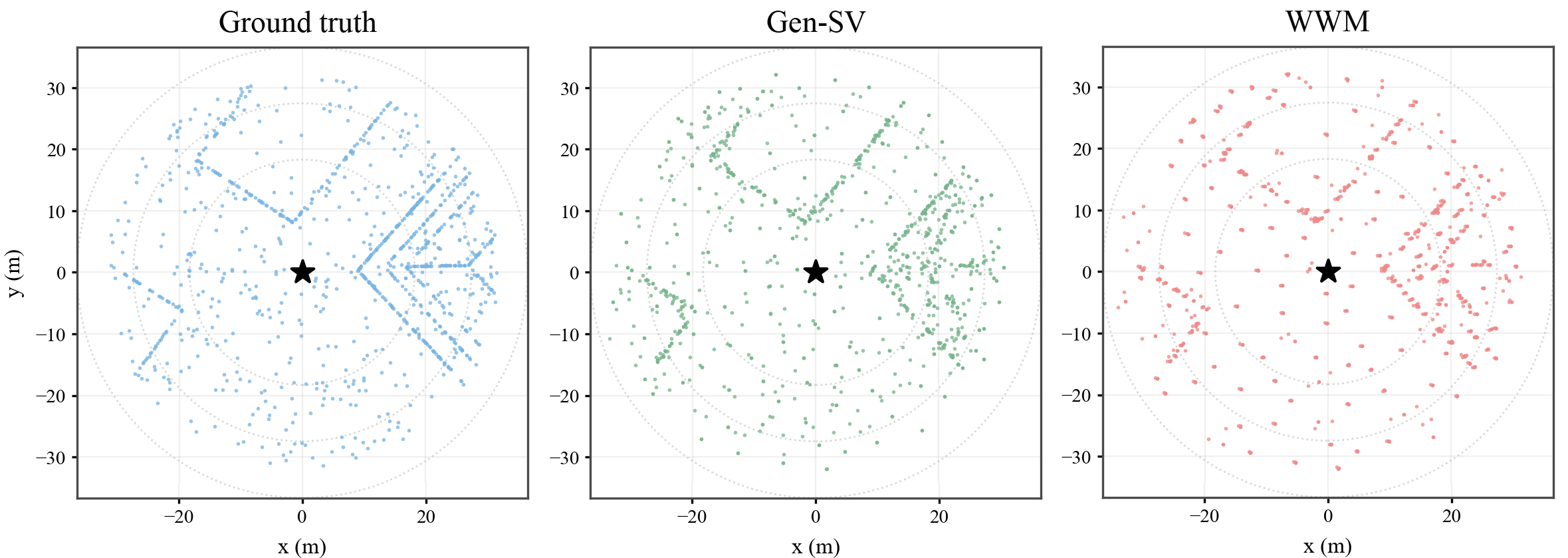}
    \caption{Qualitative examples of wireless environment reconstruction.}
    \label{fig:pointcloud_qualitative}
\end{figure}

The WWM reconstructs a UE-centered 3-D point set from CSI and the UE trajectory in the single-BS setting. 
With the pretrained backbone frozen, WWM predicts masked Point-BERT dVAE codes.
The adapted generative signal-view (Gen-SV) baseline treats its single-BS CSI frames as temporal views and uses coordinate diffusion with the same generator~\cite{xing2026multiview}. 
The random baseline matches capacity, input, pooling, readout, and generator but uses random weights. 
We report CD-L1 and the 2-m F-score. For sets $\widehat{\mathcal G}$ and $\mathcal G$, with $d(\bm x,\mathcal S)$ the nearest-neighbor distance, the CD-L1 definition is
{\small
\begin{equation}
\operatorname{CD\text{-}L1}(\widehat{\mathcal G},\mathcal G)=\tfrac{1}{2}\!\left[\tfrac{1}{|\widehat{\mathcal G}|}\!\sum_{\widehat{\bm g}\in\widehat{\mathcal G}}d(\widehat{\bm g},\mathcal G)+\tfrac{1}{|\mathcal G|}\!\sum_{\bm g\in\mathcal G}d(\bm g,\widehat{\mathcal G})\right],
\label{eq:pointcloud_cd}
\end{equation}
}
and $F@2\,\mathrm{m}=2PR/(P+R)$, where $P$ and $R$ are 2-m precision and recall.
Fig.~\ref{fig:pointcloud_quantitative} reports WWM CD-L1 $1.5018$~m and $F@2$ $0.7991$, reducing CD-L1 by 60.85\% versus random weights and 14.13\% versus Gen-SV. 
These results are consistent with a benefit from the learned multimodal predictive representation. Fig.~\ref{fig:pointcloud_qualitative} shows representative reconstructions.

\subsection{Ablation Study}

The ablation follows a progressive sequence. We compare the full WWM, WWM without Dense Predictive Loss and Deep Self-Supervision, the same variant with EM-SIGReg replaced by condition-independent SIGReg, and a task head without the pretrained backbone.
As shown in Figs.~\ref{fig:ablation_prediction} and~\ref{fig:ablation_feedback}, the full WWM achieves the highest SGCS and lowest NMSE in both tasks. Removing both supervision losses causes a small in-domain change but a larger loss under zero-shot frequency. These results indicate that token-level and intermediate-layer supervision preserves both globally coherent propagation context and locally detailed CSI structure. In the next ablation step, replacing EM-SIGReg with condition-independent SIGReg causes a further drop, especially under zero-shot frequency and tight feedback budgets. This trend supports EM-SIGReg as a better match for wireless tasks because it accounts for propagation conditions. The task-head-only control performs worst in both tasks, indicating the contribution of the pretrained WWM representation.

\begingroup
\renewcommand{\topfraction}{0.95}
\renewcommand{\textfraction}{0.05}
\renewcommand{\floatpagefraction}{0.80}
\setcounter{topnumber}{5}

\begin{figure}[!t]
    \centering
    \includegraphics[width=0.9\columnwidth]{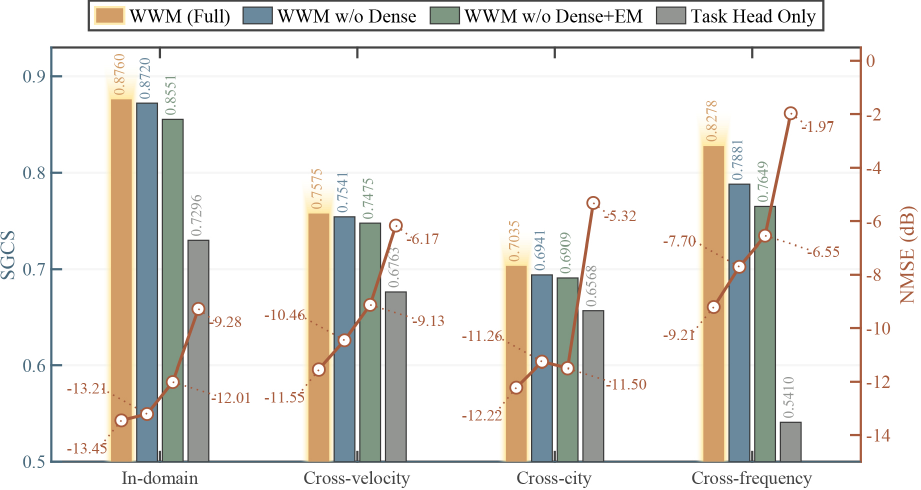}
    \caption{Progressive ablation for temporal CSI prediction.}
    \label{fig:ablation_prediction}
\end{figure}

\begin{figure}[!t]
    \centering
    \includegraphics[width=0.9\columnwidth]{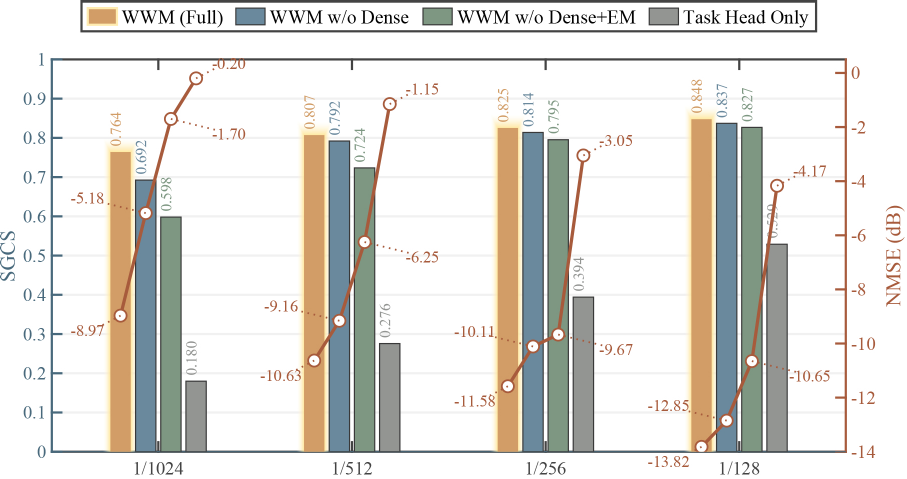}
    \caption{Progressive ablation for CSI feedback on the in-domain set.}
    \label{fig:ablation_feedback}
\end{figure}

\endgroup

\subsection{Data Efficiency and Computational Complexity}
\label{sec:complexity}

\begin{figure}[!t]
    \centering
    \includegraphics[width=0.95\columnwidth]{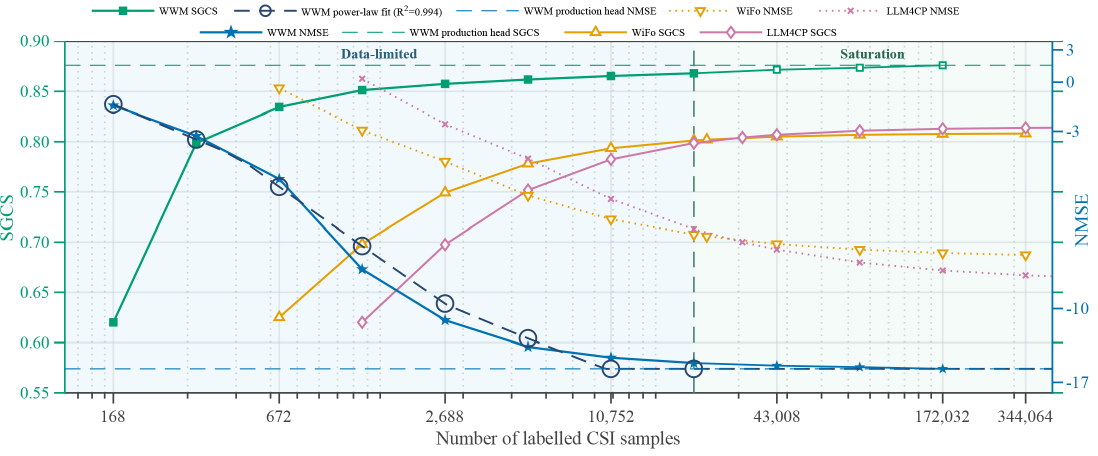}
    \caption{Data efficiency of the WWM representation as a function of labelled CSI samples.}
    \label{fig:wwm_dataset_scaling}
\end{figure}

\begin{figure}[!t]
    \centering
    \includegraphics[width=0.9\columnwidth]{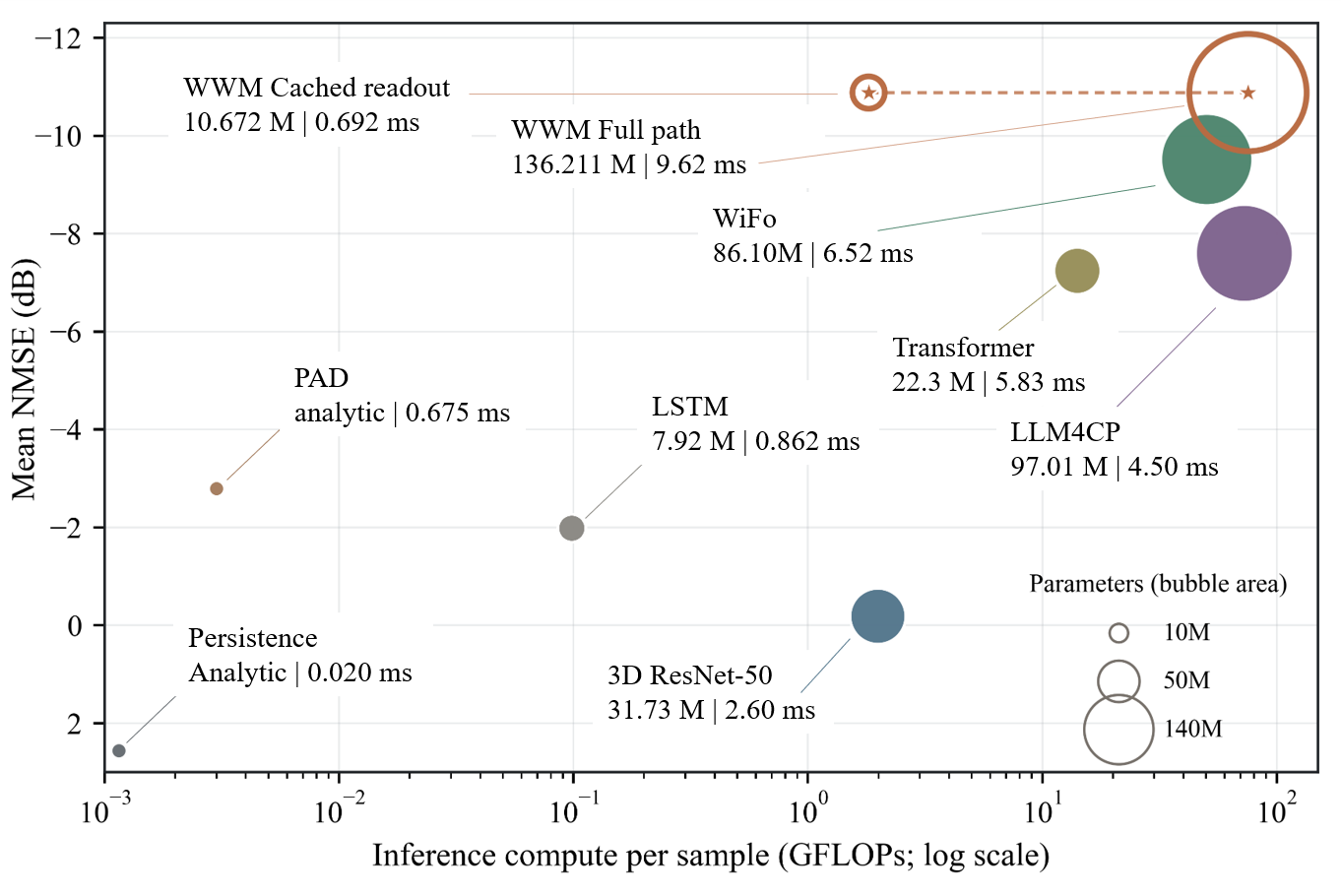}
    \caption{Accuracy--complexity tradeoff for temporal CSI prediction.}
    \label{fig:wwm_complexity_bubble}
\end{figure}

Fig.~\ref{fig:wwm_dataset_scaling} evaluates how many labelled CSI samples are needed to read out the frozen WWM representation, while Fig.~\ref{fig:wwm_complexity_bubble} compares the resulting accuracy with compute and active parameters. WWM improves rapidly in the data-limited regime and reaches a near-saturated operating point with substantially fewer samples than WiFo and LLM4CP, whose
curves continue to improve over a wider sample range.
This behavior is consistent with the world-model objective: multimodal pretraining organizes the representation around environment-conditioned propagation dynamics, so the downstream readout does not need to relearn CSI correlations from every training example. The observed trend suggests diminishing returns from adding labels after the shared propagation
state has been exposed.

The full WWM path requires 75.5 GFLOPs, close to LLM4CP at 72.6 GFLOPs; after the WWM predictive state is materialized, the cached readout activates 10.7 M parameters and 1.82 GFLOPs. 
When the same predictive state is reused across tasks or repeated queries, the multimodal encoding cost can be amortized, yielding a low marginal readout cost.

\section{Conclusion}
\label{sec:conclusion}

This paper presents WWM as a multimodal predictive backbone for AI-native air interfaces. Its encoder fuses CSI, motion, and geometry through shared attention and modality-specific experts. Dense predictive loss and deep selfsupervision preserve global and local structure, while EMSIGReg incorporates electromagnetic priors to prevent representation collapse and align latent temporal statistics with propagation conditions. Across five tasks, WWM maintains strong performance in zero-shot settings with unseen cities, velocities, and carrier frequencies. Zero-shot and ablation results suggest that WWM captures geometry- and mobility-dependent propagation structure that transfers beyond the source-domain channel statistics.

\normalsize
\appendices

\section{Derivation of the Electromagnetic Context-Relevance Weight}
\label{app:em_context}
\begingroup
\small
\setlength{\abovedisplayskip}{3pt}
\setlength{\belowdisplayskip}{3pt}
\setlength{\abovedisplayshortskip}{2pt}
\setlength{\belowdisplayshortskip}{2pt}
Let $\bm x_{\cM}\in\R^{m}$ collect the masked temporal coefficients and $\bm x_i\in\R^{b}$ collect a visible block. Under the kernel prior,
{\small
\begin{equation}
\operatorname{Cov}\begin{pmatrix}\bm x_{\cM}\\\bm x_i\end{pmatrix}
=\begin{bmatrix}
\bm K_{\cM\cM}&\bm K_{\cM i}\\
\bm K_{i\cM}&\bm K_{ii}
\end{bmatrix}\succeq\bm0.
\label{eq:app_context_joint_covariance}
\end{equation}
}
To include numerical uncertainty, observe $\bm y_i=\bm x_i+\bm n_i$, where $\operatorname{Cov}(\bm n_i)=\tau_d\bm I_b$ and $\bm n_i$ is independent of the field. For a linear estimator $\widehat{\bm x}_{\cM}=\bm A\bm y_i$, define
{\small
\begin{equation}
J(\bm A)=\E\left[\|\bm x_{\cM}-\bm A\bm y_i\|_2^2\right].
\label{eq:app_em_lmmse_objective}
\end{equation}
}
Expanding the quadratic gives
{\small
\begin{equation}
J(\bm A)={ }\operatorname{tr}(\bm K_{\cM\cM})
-2\operatorname{tr}(\bm A\bm K_{i\cM})
+\operatorname{tr}\!\left[
\bm A(\bm K_{ii}+\tau_d\bm I_b)\bm A^T\right].
\label{eq:app_em_quadratic}
\end{equation}
}
The derivative with respect to $\bm A$ is
{\small
\begin{equation}
\nabla_{\bm A}J=-2\bm K_{\cM i}
+2\bm A(\bm K_{ii}+\tau_d\bm I_b).
\label{eq:app_context_gradient}
\end{equation}
}
Because $\bm K_{ii}+\tau_d\bm I_b\succ\bm0$, the minimizer is unique and satisfies
{\small
\begin{equation}
\bm A^\star=\bm K_{\cM i}
(\bm K_{ii}+\tau_d\bm I_b)^{-1}.
\label{eq:app_em_lmmse_coeff}
\end{equation}
}
The covariance explained by this LMMSE estimator is
{\small
\begin{equation*}
\operatorname{Cov}(\widehat{\bm x}_{\cM})
=\bm A^\star(\bm K_{ii}+\tau_d\bm I_b)(\bm A^\star)^T
=\bm K_{\cM i}(\bm K_{ii}+\tau_d\bm I_b)^{-1}
\bm K_{i\cM}.
\end{equation*}
}
The residual covariance is the Schur complement of the noisy joint covariance,
{\small
\begin{equation}
\bm K_{\cM\cM}
-\bm K_{\cM i}(\bm K_{ii}+\tau_d\bm I_b)^{-1}
\bm K_{i\cM}\succeq\bm0,
\label{eq:app_em_schur}
\end{equation}
}
whose positive semidefiniteness follows from the Schur-complement theorem. Taking traces and normalizing gives~\eqref{eq:em_context_relevance}. For a scalar visible block, $b=1$, diagonal normalization gives $[\bm K]_{ii}=1$ and $\operatorname{tr}(\bm K_{\cM\cM})=|\cM_t|$. Thus,
{\small
\begin{equation}
0\leq\frac{\operatorname{tr}\operatorname{Cov}(\widehat{\bm x}_{\cM})}{\operatorname{tr}(\bm K_{\cM\cM})}\leq1,
\ \ 
\frac{\operatorname{tr}\operatorname{Cov}(\widehat{\bm x}_{\cM})}{\operatorname{tr}(\bm K_{\cM\cM})}=\frac{\sum_{m\in\cM_t}|[\bm K]_{mi}|^2}{|\cM_t|(1+\tau_d)}.
\label{eq:app_context_bounds}
\end{equation}
}
which is~\eqref{eq:em_context_scalar};~\eqref{eq:em_context_normalization} only rescales visible-block weights.

\endgroup

\section{Proof of Electromagnetic Kernel Validity and Clarke--Jakes Reduction}
\label{app:em_kernel}
\begingroup
\small
\setlength{\abovedisplayskip}{3pt}
\setlength{\belowdisplayskip}{3pt}
\setlength{\abovedisplayshortskip}{2pt}
\setlength{\belowdisplayshortskip}{2pt}
Consider $M$ spatio-temporal samples $(\bm x_i,t_i)$ and arbitrary vectors $\bm b_i\in\C^3$. Let $\bm s_i(\bm\omega)=\bm x_i+\bm v_{\bm c}t_i$. Since $\bm P_{\perp}(\bm\omega)$ is Hermitian, idempotent, and positive semidefinite, it is its own positive-semidefinite square root. Using~\eqref{eq:em_angular_kernel}, the quadratic form of the block Gram matrix is
{\small
\begin{align}
&\sum_{i=1}^{M}\sum_{j=1}^{M}
\bm b_i^H\bm K_{\mathrm{EM}}(\bm x_i,t_i;\bm x_j,t_j\mid\bm c)
\bm b_j\notag\\
&=\int_{\mathbb S^2}\nu_{\bm c}(\bm\omega)
\sum_{i,j}\bm b_i^H\bm P_{\perp}(\bm\omega)\bm b_j
e^{\mathrm j k_0\bm\omega^T(\bm s_i-\bm s_j)}
\,\mathrm d\bm\omega\notag\\
&=\int_{\mathbb S^2}\nu_{\bm c}(\bm\omega)
\left\|\sum_{i=1}^{M}\bm P_{\perp}(\bm\omega)\bm b_i
e^{-\mathrm j k_0\bm\omega^T\bm s_i}\right\|_2^2
\,\mathrm d\bm\omega\geq0.
\label{eq:app_em_psd}
\end{align}
}
Thus, every finite Gram matrix is positive semidefinite, and scalar polarization projection preserves this property. For fixed $(\bm x',t,t')$, the spatial dependence of each integrand is a plane wave. Hence,
{\small
\begin{equation}
\nabla_{\bm x}^2 e^{\mathrm j k_0\bm\omega^T\bm x}
=-k_0^2\|\bm\omega\|_2^2e^{\mathrm j k_0\bm\omega^T\bm x}
=-k_0^2e^{\mathrm j k_0\bm\omega^T\bm x}.
\label{eq:app_plane_helmholtz}
\end{equation}
}
Under the integrability condition in Lemma~\ref{lem:em_kernel}, differentiation passes through the integral and gives
{\small
\begin{equation}
(\nabla_{\bm x}^2+k_0^2)\bm K_{\mathrm{EM}}
(\bm x,t;\bm x',t'\mid\bm c)=\bm0.
\label{eq:app_kernel_helmholtz}
\end{equation}
}
The same argument applies to $\bm x'$. Projecting polarization to a scalar and restricting isotropic arrivals to a plane gives, for uniform $\phi\in[0,2\pi)$ and displacement magnitude $\bar v|t-t'|$,
{\small
\begin{equation}
k(t,t')
=\frac{1}{2\pi}\int_0^{2\pi}
e^{\mathrm j k_0\bar v(t-t')\cos\phi}\,\mathrm d\phi\
=J_0(k_0\bar v|t-t'|).
\label{eq:app_jakes_reduction}
\end{equation}
}
Substitution of $k_0=2\pi f_{\mathrm c}/c_0$ and $|t-t'|=p_T\Delta t|i-j|$ gives~\eqref{eq:jakes_kernel}. The implementation uses the calibrated effective speed $\eta\bar v$ with $\eta=0.97$.

\endgroup

\section{Proof of Conditional Propagation-Kernel Consistency}
\label{app:kernel_consistency}
\begingroup
\small
\setlength{\abovedisplayskip}{3pt}
\setlength{\belowdisplayskip}{3pt}
\setlength{\abovedisplayshortskip}{2pt}
\setlength{\belowdisplayshortskip}{2pt}
Fix a condition bucket $g$ and let $\bm z_g\sim\cN(\bm0,\bm K_g^{\star})$. For the retained eigenspace of the assumed kernel, define
{\small
\begin{equation}
\bm\Sigma_g^{\mathrm w}
=\bm W_g\bm K_g^{\star}\bm W_g^T,
\qquad
\widetilde{\bm z}_g=\bm W_g\bm z_g.
\label{eq:app_kernel_whitened_covariance}
\end{equation}
}
For any unit direction $\bm b\in\mathbb S^{r-1}$, the projected variable is Gaussian,
{\small
\begin{equation}
\bm b^T\widetilde{\bm z}_g
\sim\cN\!\left(0,\bm b^T\bm\Sigma_g^{\mathrm w}\bm b\right),
\end{equation}
}
and its characteristic function is
{\small
\begin{equation}
\E\!\left[e^{\mathrm{i}\omega\bm b^T\widetilde{\bm z}_g}\right]
=\exp\!\left(-\frac{\omega^2}{2}
\bm b^T\bm\Sigma_g^{\mathrm w}\bm b\right).
\label{eq:app_kernel_projection_cf}
\end{equation}
}
Because the population SIGReg integrand is nonnegative and continuous and $\varphi_0(\omega)>0$, zero loss equates the projected characteristic function to $\exp(-\omega^2/2)$ on $[-\Omega,\Omega]$. At any nonzero $\omega$, comparison with~\eqref{eq:app_kernel_projection_cf} gives $\bm b^T\bm\Sigma_g^{\mathrm w}\bm b=1$ for every $\bm b\in\mathbb S^{r-1}$. Thus, the symmetric matrix $\bm\Sigma_g^{\mathrm w}-\bm I_r$ has zero quadratic form, implying $\bm\Sigma_g^{\mathrm w}=\bm I_r$ and $\widetilde{\bm z}_g\sim\cN(\bm0,\bm I_r)$. This proves the forward implication in~\eqref{eq:kernel_consistency}; the reverse follows because a standard Gaussian has the target projected characteristic function.

For $r=T$, substituting $\bm W_g=\bm\Lambda_g^{-1/2}\bm U_g^T$ into $\bm\Sigma_g^{\mathrm w}=\bm I_r$ yields the full-rank result $\bm K_g^{\star}=\bm U_g\bm\Lambda_g\bm U_g^T=\bm K_g$. For $r<T$, left- and right-multiplication by $\bm\Lambda_{g,r}^{1/2}$ gives only the retained-subspace relation below; the orthogonal complement remains unconstrained.
{\small
\begin{equation}
\bm U_{g,r}^T\bm K_g^{\star}\bm U_{g,r}
=\bm\Lambda_{g,r}.
\label{eq:app_kernel_rank_cases}
\end{equation}
}
Projecting back gives $\operatorname{Cov}(\bm\Pi_{g,r}\bm z_g\mid g)=\bm U_{g,r}\bm\Lambda_{g,r}\bm U_{g,r}^T=\bm K_{g,r}$, proving Corollary~\ref{cor:covariance_recovery}. Thus, a constant state or a covariance of rank below $r$ cannot achieve $\bm I_r$ within the retained subspace.

\endgroup

\section{Proof of EM-Tangent Exclusion and Temporal-Rank Bound}
\label{app:tangent_rank}
\begingroup
\small
\setlength{\abovedisplayskip}{3pt}
\setlength{\belowdisplayskip}{3pt}
\setlength{\abovedisplayshortskip}{2pt}
\setlength{\belowdisplayshortskip}{2pt}
For a constant temporal representation, $\Delta\bm z_{n,t}=\bm0$ and $e_{n,t}=0$. With $\mathcal I_+=\{(n,t):d_{\mathrm{EM},n,t}^2>0\}\neq\varnothing$,~\eqref{eq:em_tangent_scale} gives
{\small
\begin{equation}
\cL_{\mathrm{tan}}^{\mathrm{scale}}
\geq\frac{1}{N_\Delta}\sum_{(n,t)\in\mathcal I_+}
\left[\log\frac{\epsilon_t}
{a_{\mathrm{em}}d_{\mathrm{EM},n,t}^2+\epsilon_t}\right]^2>0.
\label{eq:app_tangent_positive}
\end{equation}
}
Strictness follows from $\mathcal I_+\neq\varnothing$. Since the squared energy has zero gradient at exact collapse, the vector term supplies a first-order escape direction,
{\small
\begin{equation}
e_{n,t}=\frac{1}{q}\Delta\bm z_{n,t}^T
\bm Q\bm Q^T\Delta\bm z_{n,t},
\ \ 
\nabla_{\Delta\bm z_{n,t}}e_{n,t}
=\frac{2}{q}\bm Q\bm Q^T\Delta\bm z_{n,t},
\label{eq:app_tangent_zero_gradient}
\end{equation}
}
which vanishes at $\Delta\bm z_{n,t}=\bm0$. For the vector term, let $\bm\psi_\delta$ be the componentwise Huber derivative, with $[\bm\psi_\delta(\bm r)]_j=r_j$ for $|r_j|\leq\delta$ and $\delta\operatorname{sign}(r_j)$ otherwise. The derivative of a summand in~\eqref{eq:em_tangent_vector} is
{\small
\begin{equation}
\nabla_{\Delta\bm z}\operatorname{Huber}
(\bm Q^T\Delta\bm z-\bm t)
=\bm Q\bm\psi_\delta(\bm Q^T\Delta\bm z-\bm t).
\label{eq:app_huber_gradient}
\end{equation}
}
At zero, this derivative is $\bm Q\bm\psi_\delta(-\bm t)\neq\bm0$ when $\bm t\neq\bm0$, proving Proposition~\ref{prop:tangent_noncollapse}.

For the rank bound, let the nonzero eigenvalues of the positive-semidefinite matrix $\widehat{\bm C}_\Delta$ be $\sigma_1,\ldots,\sigma_s$, where $s\leq k$. Orthogonal invariance gives
{\small
\begin{align}
\|\widehat{\bm C}_\Delta-\bm I_q\|_F^2
&=\sum_{j=1}^{s}(\sigma_j-1)^2
+\sum_{j=s+1}^{q}(0-1)^2\notag\\
&=\sum_{j=1}^{s}(\sigma_j-1)^2+q-s\geq q-k.
\label{eq:app_low_rank}
\end{align}
}
Equality occurs when $s=k$ and all nonzero eigenvalues equal 1.

\endgroup

\begingroup
\bibliographystyle{IEEEtran}
\bibliography{reference}
\endgroup

\end{document}